\documentclass[aps,pre,twocolumn,superscriptaddress,nofootinbib]{revtex4-2}

\usepackage{amsmath,amssymb}
\usepackage{graphicx,soul}
\usepackage{xcolor,comment}
\usepackage{hyperref}
\usepackage{multirow}

\newcommand{\avg}[1]{\left\langle #1\right\rangle}
\newcommand{\ovl}[1]{\overline{#1}}

\newcommand{\ac}{\text{ac}}

\let\epsilon\varepsilon

\makeatletter
\def\doauthor#1#2#3{%
  \ignorespaces#1\unskip\@listcomma
  \begingroup
   #3%
  \@if@empty{#2}{\endgroup{}{}}{\endgroup{\comma@space}{}\frontmatter@footnote{#2}}%
  \extra@authormark
  \space \@listand
}
\gdef\extra@authormark{}
\DeclareRobustCommand\equaldagger{%
  \gdef\extra@authormark{\comma@space\frontmatter@footnotemark{2}\gdef\extra@authormark{}}}
\makeatother

\begin{document}

\title{Collective control of acidification in metabolically heterogeneous cell populations}

\author{Daniele Carichini}
\affiliation{Dipartimento di Fisica, Sapienza Universit\`a di Roma, Piazzale Aldo Moro 2, 00185 Roma, Italy}

\author{Anna Paola Muntoni}
\affiliation{Politecnico di Torino, Corso Duca degli Abruzzi 24, 10129 Torino, Italy}
\affiliation{Italian Institute for Genomic Medicine, Candiolo, Italy}

\author{Andrea De Martino\texorpdfstring{\equaldagger}{}}
\email[Corresponding author: ]{andrea.demartino@polito.it}
\affiliation{Politecnico di Torino, Corso Duca degli Abruzzi 24, 10129 Torino, Italy}
\affiliation{Italian Institute for Genomic Medicine, Candiolo, Italy}

\author{Enzo Marinari}
\thanks{These authors contributed equally to this work.}
\affiliation{Dipartimento di Fisica, Sapienza Universit\`a di Roma, Piazzale Aldo Moro 2, 00185 Roma, Italy}
\affiliation{CNR-NANOTEC, Sapienza Universit\`a di Roma, Piazzale Aldo Moro 2, 00185 Roma, Italy}
\affiliation{INFN, Sezione di Roma, Italy}

\begin{abstract}
Fast-growing cells tend to excrete fermentation products like acetate or lactate even in the presence of oxygen, a phenomenon known as `overflow metabolism'. When the acids excreted by one cell can be taken up and respired by other cells, the environmental acid level reflects the balance of acid production and consumption within the population. We study a solvable mean-field model of a metabolically heterogeneous population in which fermenting cells excrete acid that respiring cells can consume. The population self-organizes in two distinct phases: a clean phase in which acid consumption matches supply, and an acidic phase in which consumption saturates and excess acid production accumulates in the environment. Heterogeneous populations can therefore display substantial latent overflow when the medium is clean. While the transition point is fixed by the mean cellular respiratory investment relative to the glycolytic drive, population density, uptake affinity, and metabolic heterogeneity control the sharpness of the transition, the amount of acid exchanged, and the relaxation rate of the acid level. Results are robust to several extensions and reproduce different empirical datasets characterizing overflow in {\it Escherichia coli}. Finally, we show that acid-driven repression of respiration can induce bistability and hysteresis at high density and/or acid toxicity. 
\end{abstract}

\maketitle

\section{Introduction}

Fast-growing cells tend to excrete fermentation byproducts even when oxygen is available, and respiration would extract more energy (ATP) for the same amount of incoming carbon. This phenomenon, called `overflow metabolism', is observed widely in bacteria, yeast, fungi and mammalian cells, where it is known as the Warburg effect \cite{DeDeken1966,Wolfe2005,VanderHeiden2009,Vazquez2017book,gosselin2025overflow}. In many cases, overflow presents itself as a roughly threshold-linear dependence of acid excretion on growth rate \cite{nanchen2006nonlinear,Valgepea2010,vazquez2010catabolic,huberts2012flux,Basan2015}. The case of {\it Escherichia coli} growing on glycolytic substrates has been especially well characterized experimentally, making it a benchmark for theories addressing the interplay between metabolism, regulation and growth \cite{deGroot2020}.

Most theoretical approaches to overflow frame a cell's choice between fermentation and respiration as the result of an optimization problem (e.g. maximize ATP yield) subject to constraints like volume occupancy \cite{Vazquez2008,Vazquez2016}, membrane occupancy \cite{Zhuang2011,Szenk2017}, rate-yield trade-offs in ATP synthesis \cite{Molenaar2009}, and proteome costs \cite{mori2016constrained,Mori2019}. Such frameworks effectively describe populations in terms of a `representative cell' that responds to a purely external signal (carbon availability). Acid, in particular, is usually treated as a waste product of fermentation which does not feed back on the metabolic choices of cells, except via a global repression of growth that, however, occurs when acid levels become especially high \cite{da1996kinetic,Pinhal2019}. On the other hand, fermentation products are known to impact cells in more subtle ways. For instance, acetate modulates glucose uptake and reshapes the expression profiles of glycolytic and TCA-cycle genes in {\it E. coli} \cite{Millard2021,Millard2023}. Moreover, high extracellular acid concentrations can reverse the acetate flux from export to import \cite{Enjalbert2017}, implying that the acid excreted by one cell can be taken up by another \cite{Treves1998,Cole2015,Wolfsberg2018}. 

This kind of coupling, which has also been observed as `lactate shuttles' in a number of different systems  \cite{Pellerin1994,raamsdonk2001co,Sonveaux2008,Pavlides2009,Brooks2009,hui2017glucose}, opens the possibility that heterogeneous populations of acid producers and consumers collectively shape the acidity of their environment. Stated differently, whether the medium in which a population lives is clean or acidified might be, to some extent at least, a property that is not predictable from cell-autonomous decisions between fermentation and respiration \cite{ratzke2018modifying}. Such a scenario has recently been investigated at single-cell resolution by a combination of experimental and theoretical tools. For instance, the coexistence of acid producers and consumers has been found in co-cultures of cancer cells and fibroblasts \cite{Onesto2023} and in cyanobacterial populations \cite{FerreroFernandez2025}. On the theoretical side, models ranging from two-cell systems  \cite{massucci2013energy,Capuani2015} to spatially extended populations \cite{Cossio2017,Narayanankutty2025} have shown that the recycling of overflow products can generate collective phases, including sharp transitions to acidic environments, cooperative regimes, and bistability. The common message is that acid spillover can result from the balance of exchanges within the population rather than from the behavior of individual cells.

Here we study a minimal, analytically tractable mean-field model of a metabolically heterogeneous population of cells aiming to specifically characterize its collective behavior. Each cell is described by a single variable $r$ representing its respiratory investment, while the population is described by a probability density $p(r)$. Most importantly, acid produced by some cells (producers) can be utilized by other cells (consumers), and the bulk acid level is determined self-consistently by the actions of all cells. The model displays a continuous transition between a clean phase, in which acid consumption matches production nearly perfectly, and an acidic phase in which production overcomes consumption and acid spills over into the medium. The threshold separating the two regimes is controlled by the mean relative respiratory investment of cells, while the sharpness of the transition is modulated by metabolic heterogeneity and by the density of cells in the population, and acid consumption is maximal at the transition. Results are robust to perturbations including an external acid source, sensing noise, acid-dependent repression of glycolysis, and local effects in stress levels. To validate the model, we compare its predictions with different datasets characterizing overflow in {\it E. coli} \cite{Basan2015,Millard2021,Enjalbert2017}. Finally, we show that, if acid induces a repression of respiratory pathways, a positive feedback is established that can make the transition first-order (discontinuous), leading to hysteresis in acid stress.

\section{Results}

\subsection{Model definition}

\begin{figure*}
    \centering
    \includegraphics[width=1.\linewidth]{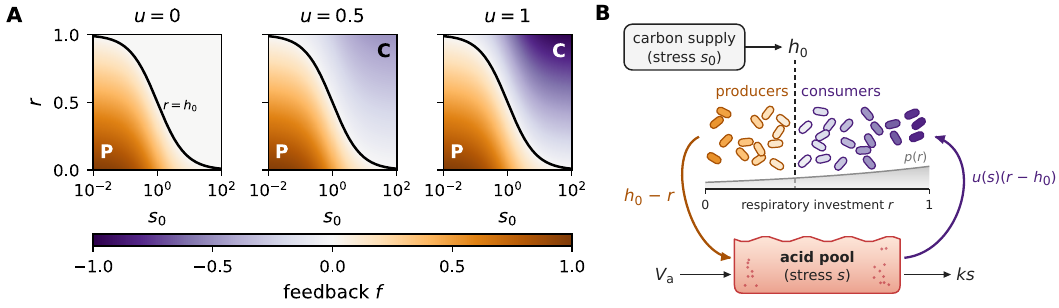}
    \caption{(A) Strategy space. Feedback function $f$ (Eq. (\ref{dfghj})) versus carbon stress $s_0$ (in units of $K_0$) and respiratory investment $r$ for $u=0$ ($s=0$), $u=1/2$ ($s=K_s$), and $u=1$ ($s\to\infty$). The continuous line is $r=h_0=1/(1+s_0)$. Cells below the line ferment and release an amount of acid equal to the imbalance between the glycolytic drive $h_0$ and $r$, independently of $s$ (orange scale); cells above the line respire and consume acid at a rate that increases with $s$ (purple scale). (B) Schematic representation of the model: in a population of cells subject to an exogenously controlled stress due to primary carbon availability, fermenting cells excrete acid into a shared pool which respiring cells can access for consumption; the environmental (bulk) acid stress derives from the combined activity of producers and consumers.}
    \label{fig1}
\end{figure*}

\paragraph*{Cellular metabolic strategies.} We consider a population of cells that only differ in their metabolic state, which is assumed to be encoded in a dimensionless variable $0\leq r\leq 1$. $r$ represents the cell's respiratory investment (that is, the fraction of metabolic resources it allocates to respiratory pathways); $r=0$ (resp. $r=1$) corresponds to a purely fermentative (resp. purely respiratory) strategy. The population is described by a probability density $p(r)$, which we assume to be given, and will be specified in the next sections. 

Cells experience two sources of stress: an exogenous stress $s_0\geq 0$ associated with primary-carbon availability (a proxy for the inverse glucose level in the medium), and an acid stress $s\geq 0$ associated with environmental acidification (a proxy for the level of organic acids in the medium). $s$ is assumed to have both an endogenous component, due to the population itself, and an exogenous one, due to acid being supplied to the medium from the outside. The way in which a cell contributes to $s$ is described by a feedback function $f\equiv f(r|s_0,s)$, such that $f>0$ if the cell produces and exports acid as a fermentation byproduct, while $f<0$ if the cell imports and consumes acid. We assume that
\begin{gather}\label{dfghj}
f=
\begin{cases}
h_0-r>0&\text{for $r<h_0$}\\
-u(s)(r-h_0)\leq 0&\text{for $r>h_0$}
    \end{cases}~~.
\end{gather}
The quantity $0\leq h_0\leq 1$, which we call the `glycolytic drive', represents a proxy for the uptake rate of primary carbon, which increases as $s_0$ decreases (higher glucose availability implies higher drive); the function $0\leq u\leq 1$ instead controls the rate of acid uptake, which increases as $s$ increases, with $u(0)=0$. In the following, we take
\begin{gather}\label{jsndy}
    h_0=\frac{1}{1+s_0/K_0}~~~,~~~ u(s)=\frac{s/K_s}{1+s/K_s}~~,
\end{gather}
with constants $K_0>0$ and $K_s>0$ representing, respectively, the carbon stress at which $h_0$ is halved ($K_0$) and the inverse-affinity of cells for acid uptake ($K_s$; lower $K_s$ means higher affinity). By (\ref{jsndy}), consumption cannot occur if $s=0$ and saturates when $s\gg K_s$. 

In short, when the glycolytic drive $h_0$ (which only depends on $s_0$) exceeds the respiratory investment $r$, incoming carbon cannot be entirely processed through respiration; the excess is therefore fermented, leading to acid excretion ($f>0$). Vice-versa, i.e. if $r$ exceeds $h_0$, the extra respiration capacity can be used to import and process acid ($f<0$), provided acid is available in the medium ($s>0$). Note that acid production and consumption have different slopes in $r$ ($-1$ and $-u$ with $u\leq 1$, respectively), to reflect the fact that flux bounds are assumed to be more constraining on the import side. In addition, for any fixed $s_0$,
\begin{gather}\label{gbvfh}
    -(1-h_0)\leq f\leq h_0~~.
\end{gather}
The resulting space of metabolic strategies is shown in Fig. \ref{fig1}A.

In the following, we assume that $p(r)$ is independent of both $s_0$ and $s$. In other terms, the environment only affects cells through the glycolytic drive and through $u$. It is clearly reasonable to think that regulation may implement responses to stress directly into $p(r)$. Our restrictive choice serves the purpose of focusing the analysis on the effects due to inter-cellular interactions (more specifically, to the cross-feeding of acid). 

\paragraph*{Acid stress dynamics.} We assume that the metabolic strategies of cells, set by regulation, change slowly compared to $s$, so that $p(r)$ can be taken to be fixed while $s$ equilibrates. The acid stress then obeys the mass balance equation (Fig. \ref{fig1}B)
\begin{gather}\label{ynlfh}
\dot{s}=v_a+\chi\rho m(s)-ks~~,
\end{gather}
where $v_a\geq 0$ denotes the rate of change of $s$ due to acid being supplied from the outside, $m=\avg{f}\equiv\int_0^1 f(r|s_0,s)p(r)dr$ is the population-averaged feedback (the net contribution of an average cell to the acid pool), $\rho>0$ is the density of cells, $\chi>0$ is a conversion factor (the acid stress generated per unit time and density by a unit $m$), and $k>0$ is the acid-buffering rate of the medium. Note that, because $u(0)=0$, $f(r|s_0,0)\geq 0$ for all $r$, so $m(0)\geq 0$ and $\dot{s}\geq 0$ at $s=0$, implying that $s$ remains non-negative by construction. Moreover, for $\rho\to 0$ (i.e. in a highly diluted population), $s\to v_a/k\equiv s_a$ asymptotically, while $m=\avg{f(r|s_0,s_a)}$: an `isolated cell' can respond to an externally imposed acid level by producing acid ($m>0$) or consuming acid ($m<0$), but this will not affect the bulk stress. 

To better characterize the dynamics, it is convenient to define 
$\gamma\equiv\chi/k$ (the acid stress generated endogenously per unit $m$ and unit density, or the `effective toxicity' of the acid) and re-cast (\ref{ynlfh}) as
\begin{gather}\label{ynlfh2}
\dot{s}=k\left(s_a+\gamma\rho m(s)-s\right)~~.
\end{gather}
Because $|m|\equiv|\avg{f}|\leq 1$ (see (\ref{gbvfh})), the endogenous contribution to $\dot{s}$ varies between $\pm\gamma\rho$. It is therefore convenient to measure $s$ in units of $\gamma\rho$. Re-scaling time with $1/k$ one then has
\begin{gather}\label{ynlfh3}
\dot{\ovl{s}}=\ovl{s}_a+m(\ovl{s})-\ovl{s}~~,
\end{gather}
where $\ovl{s}\equiv s/(\gamma\rho)$ and  $\ovl{s}_a\equiv s_a/(\gamma\rho)$. Now $u$ has the form $u=\ovl{s}/(\ovl{s}+1/J)$  with $J\equiv\gamma\rho/K_s$ a re-scaled affinity, equal to the ratio between the population-level acid scale and the cellular threshold for uptake (see (\ref{jsndy})). High affinity for acid uptake (i.e. low $K_s$) is therefore equivalent to high density. In practice, because acid uptake is forbidden ($u\to 0$) for $J\to 0$ and is maximal ($u\to 1$) for all $\ovl{s}>0$ when $J\to\infty$, $J$ controls how strongly the uptake system responds to acid stress relative to acid buffering by the medium, independent of whether acid is produced endogenously or supplied exogenously. We will thus refer to $J$ as the `remediation strength'.

\paragraph*{Bulk acid stress.} With these choices, the steady state of (\ref{ynlfh3}) is given self-consistently by 
\begin{gather}\label{kfdth}
\ovl{s}=\ovl{s}_a+m(\ovl{s})~~,\\
m=\avg{f}=P-u(\ovl{s})\,C~~,\label{ohbgn}\\
P=\avg{(h_0-r)\theta(h_0-r)}~~,\label{ojbdq}\\
C=\avg{(r-h_0)\theta(r-h_0)}~~,\label{ojbdq1}\\
h_0=\frac{1}{1+s_0}~~~,~~~ u(\ovl{s})=\frac{J\,\ovl{s}}{1+J\,\ovl{s}}~~,\label{kfdth2}
\end{gather}
where $\theta(x)$ is the Heaviside step function, i.e. $\theta(x)=1$ for $x>0$ and $0$ for $x<0$. In the following, we opted to measure $s_0$ in units of $K_0$. The quantities $P$ and $C$ represent, respectively, the acid produced per cell and the per-cell consumption capacity, i.e. the maximum acid uptake achievable given $p(r)$ and $s_0$. Note that
\begin{gather}\label{hnbgf}
    P\leq h_0\leq 1~~~,~~~ C\leq 1-h_0\leq 1~~.
\end{gather}

Eq. (\ref{kfdth}) simply states that acid stress results from the mismatch between the total per-cell acid supply $S=\ovl{s}_a+P$ (sum of endogenous and exogenous contributions) and the per-cell consumption $uC\equiv U$, i.e. $\ovl{s}=S-U$. Besides the parameters characterizing $p(r)$, the model thus depends only on three quantities, namely $s_0$ (the primary-carbon stress), $\ovl{s}_a$ (the external acid load per cell), and $J$ (the remediation strength). 

Note that, because $\ovl{s}\geq 0$, (\ref{kfdth}) implies that $m\geq -\ovl{s}_a$: states in which acid consumption exceeds endogenous production ($m<0$) are only viable in presence of an external acid load. For a closed system with $\ovl{s}_a=0$, instead, $m\geq 0$. On the other hand, for any finite $J$, perfect cleanup ($\ovl{s}=0$) is possible only if $\ovl{s}_a=0$, since $\ovl{s}=0$ implies $u=0$ and hence $m\geq 0$, i.e. $\ovl{s}\geq\ovl{s}_a$. For $\ovl{s}_a>0$, then, clean states are bound to have small but non-zero $\ovl{s}$, 
which requires $m\simeq -\ovl{s}_a$. Since $m\geq -(1-h_0)$, though, near-perfect cleanup is only possible if $\ovl{s}_a<1-h_0$, i.e. if the per-cell external load does not exceed the maximal per-cell cleanup capacity (see (\ref{hnbgf})), which is achieved when $p(r)=\delta(r-1)$ and all cells are pure respirers. By contrast, partial remediation ($\ovl{s}<\ovl{s}_a$ or $m<0$) can be obtained for any $\ovl{s}_a>0$.

We are interested in characterizing the stress profile generated by a population described by a given $p(r)$; in particular, we will focus on the extent to which the population can control endogenous acidification and/or remediate an exogenous one, by exchanging acid. Since $u$ increases in $\ovl{s}$ while neither $S$ nor $C$ depend on $\ovl{s}$, the quantity $S-uC$ decreases with $\ovl{s}$. The solution of (\ref{kfdth}) is therefore unique, corresponding to the only non-negative root of a quadratic equation in $\ovl{s}$ (Supporting Information, Sec. \ref{jsnfb}). This reflects the stabilizing effect of the negative feedback loop driven by $u$ that the model implicitly encodes (larger values of $\ovl{s}$ increase the consumption per cell $U$, which lowers $\ovl{s}$). Linear stability analysis indeed shows (Supporting Information, Sec. \ref{atkcn}) that perturbations to the steady state ($\delta \ovl{s}$) decay according to
\begin{equation}\label{tsjzu}
\frac{d}{dt}\delta \ovl{s}=-\left[1+\frac{J\,C}{(1+J\,\ovl{s})^2}\right]\,\delta\ovl{s}\equiv -\Gamma\,\delta\ovl{s}~~.
\end{equation}
Because $\Gamma\geq 1$, the steady state is stable; moreover, $\Gamma$ equals the buffering rate of the medium (which is equal to $1$ for the re-scaled dynamics (\ref{ynlfh3})) plus a term that equals the rate at which consumers increase $U$ when $\ovl{s}$ increases (since $\frac{\partial U}{\partial\ovl{s}}\equiv U'=u'C$), which is largest when $J\,\ovl{s}\ll 1$. Finally, note that, by (\ref{kfdth}),
\begin{gather}
    \frac{d\ovl{s}}{d\ovl{s}_a}=\frac{1}{\Gamma}~~.
\end{gather}
Higher $\Gamma$ (i.e. faster relaxation) therefore implies a stronger buffering of exogenous acid stress (i.e. better response to external loads).

\subsection{Emergent acid stress}

In the limit $J\to\infty$ (i.e. when $u\to 1$ for any $\ovl{s}>0$), one sees that (Supporting Information, Sec. \ref{yahhd})
\begin{gather}\label{hdtwg}
    \ovl{s}=\max\{0,S-C\}~~.
\end{gather}
In other words, the environment is clean ($\ovl{s}=0$) if per-cell acid consumption capacity exceeds per-cell acid supply; otherwise it is acidic ($\ovl{s}>0$), with the level of acid stress equal to the supply-capacity imbalance. In turn, the consumption per cell, i.e. $U\equiv uC=S-\ovl{s}$, equals $S$ in the clean phase (where consumption is below capacity) and $C$ in the acidic phase (where consumption capacity is saturated and overcome by supply). In other terms,
\begin{gather}\label{yhnbv}
    U=\min\{S,C\}~~.
\end{gather}
The clean-to-acidic transition therefore arises because the per-cell consumption capacity saturates. Since, by (\ref{ojbdq}) and (\ref{ojbdq1}), $P-C=h_0-\avg{r}$ for any $p(r)$, one has that
\begin{gather}
    S-C=\ovl{s}_a+h_0-\avg{r}~~.
\end{gather}
In other terms, the stress level in the acidic phase increases linearly with the difference between glycolytic drive and mean respiratory investment, i.e. with the carbon flux that cannot be processed by respiration. The transition point is defined by $S=C$, i.e. by
\begin{gather}\label{hmwsy}
\avg{r}=h_0+\ovl{s}_a~~.
\end{gather}
Note that the transition only exists, i.e. it occurs at some $\avg{r}<1$, if $\ovl{s}_a<1-h_0$, that is, if the load is remediable. In this case, if $C$ decreases and $S$ increases as $\avg{r}$ decreases, $U$, Eq. (\ref{yhnbv}), peaks exactly at the transition point where $S=C$. If the load is not remediable, $S>C$ and consumption is always saturated. 

Importantly, again by (\ref{ojbdq}) and (\ref{ojbdq1}), one has that
\begin{gather}
    P+C=\avg{|r-h_0|}\label{wifhb}
\end{gather}
always. In other terms, the sum of per-cell production and consumption is tied to the spread of metabolic strategies around the glycolytic drive. At the transition, i.e. when $C=S\equiv\ovl{s}_a+P$, one therefore has per-cell consumption and production given by
\begin{gather}
U=C=\frac{1}{2}\left(\ovl{s}_a+\avg{|r-h_0|}\right)~~,\\
P=\frac{1}{2}\left(\avg{|r-h_0|}-\ovl{s}_a\right)~~.
\end{gather}

For large but finite $J$ (or $\rho\gg K_s/\gamma$), the transition turns into a smooth crossover. Specifically, one finds that
\begin{gather}
    \ovl{s}\simeq
    \begin{cases}
    \frac{1}{J}\frac{S}{C-S}&\text{for $\avg{r}-h_0-\ovl{s}_a\gg w$}\\
    S-C&\text{for $h_0+\ovl{s}_a-\avg{r}\gg w$}
    \end{cases}~~,
\end{gather}
where $w\simeq\sqrt{S/J}$ for $JS\gg 1$. In other words, a large, finite $J$ introduces a crossover window of size $w$ around the transition point defined by $S=C$, which shrinks as $1/\sqrt{J}$ when $J$ increases.

Along the low-stress branch, where $\ovl{s}$ is of order $1/J$, nearly all acid supply is remediated while acid consumption per cell is below capacity ($u\simeq S/C<1$); in physical units, recalling that $\ovl{s}=s/(\gamma\rho)$, this regime is characterized by $s\propto K_s$ (so that higher affinity for acid uptake means lower bulk stress). Along the high-stress branch, instead, $\ovl{s}$ is of order 1 (independent of $J$), consumption per cell is saturated ($u\simeq 1$) and excess acid stays in the medium, so that $\ovl{s}$ increases linearly with $h_0-\avg{r}$; here, bulk stress is proportional to the population density $\rho$ (higher density means higher stress). Finally, at the transition point where $S=C$ one finds $\ovl{s}\simeq\sqrt{S/J}$. Note that, measuring both $\ovl{s}$ and the supply-capacity imbalance in units of $w$, one finds that 
\begin{gather}\label{laybw}
    \ovl{s} \simeq w\,\psi\left(\frac{S-C}{w}\right)~~,\\
    \psi(z)=\frac{1}{2}\left(z+\sqrt{z^2+4}\right)~~.\label{laybw1}
\end{gather}
In other terms, the bulk stress can be written in scaling form, such that curves for $\ovl{s}$ obtained for different $s_0$, $\ovl{s}_a$, $J$ and $p(r)$ all collapse onto $\psi$. The clean branch corresponds to $z\ll -1$ (in which case $\psi\sim 1/|z|$), while the acidic branch corresponds to $z\gg 1$ (in which case $\psi\sim z$).

The behavior of the decay rate $\Gamma$ (see (\ref{tsjzu})) across the regimes just outlined for large $J$ is especially instructive. On the clean branch, 
\begin{gather}\label{iytgb}
    \Gamma\simeq 1+J\,\frac{(C-S)^2}{C}~~.
\end{gather}
If $C\gg S$ (i.e. deep in the clean phase), $\Gamma\simeq 1+JC\gg 1$: relaxation is much faster than buffering by the medium. At the crossover, where $S=C$ and $\ovl{s}\simeq \sqrt{S/J}$, one instead has
\begin{gather}
    \Gamma\simeq 1+\frac{C}{S}=2~~.
\end{gather}
Finally, on the acidic branch, 
\begin{gather}
    \Gamma\simeq 1+\frac{C}{J(S-C)^2}~~,
\end{gather}
which is close to 1 (i.e. indistinguishable from the buffering rate of the medium) when $J(S-C)^2\gg C$. Upon crossing the transition, therefore, relaxation slows down by a large factor of order $JC$, as $\Gamma$ falls from $\simeq JC$ in the clean phase to $\simeq 1$ in the acidic phase. In physical units, the stress level relaxes at rate $k\Gamma$, which is $\simeq\chi\rho C/K_s$ deep in the clean phase and $\simeq k$ in the acidic phase.

\begin{figure*}
    \centering
    \includegraphics[width=1\linewidth]{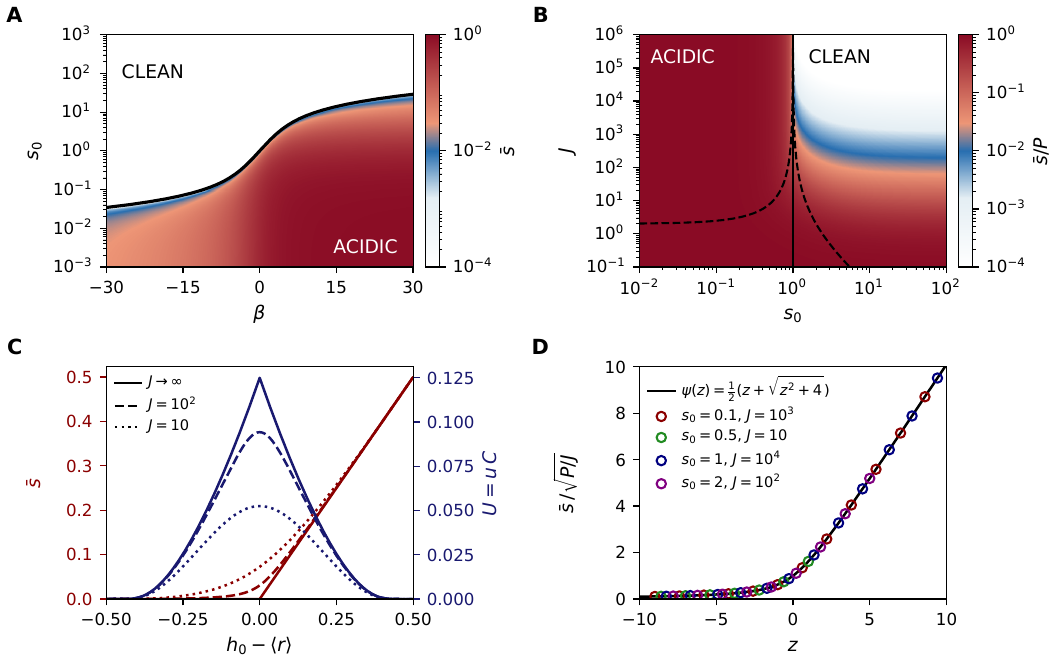}
    \caption{Closed system ($\ovl{s}_a=0$), exponentially-biased population ($p(r)\sim e^{-\beta r}$). (A) Phase diagram in the $(\beta,s_0)$ plane in the limit $J\to\infty$ (high remediation strength); the black line corresponds to the phase boundary $\avg{r}=h_0$. (B) Fraction of produced acid that stays in the environment ($\ovl{s}/P$) as a function of $s_0$ and $J$ for $\beta=0$. The vertical line marks the clean-acidic transition ($h_0=\avg{r}$). The dashed lines delimit instead the crossover region defined by $|h_0-\avg{r}|=\sqrt{P/J}$. (C) Bulk acid stress $\ovl{s}$ (left axis) and per-cell consumption $U\equiv uC$ (right axis) as a function of $h_0-\avg{r}$ for $s_0=1$ and different values of the remediation strength $J$. (D) Collapse of the re-scaled acid stress $\ovl{s}/\sqrt{P/J}$ onto the scaling function $\psi$ (Eq.~(\ref{laybw1})) for different values of $s_0$ and $J$. Here $z=(P-C-1/J)/w$.}
    \label{fig2}
\end{figure*}

\subsection{Closed system ($\ovl{s}_a=0$)}

For $\ovl{s}_a=0$, bulk acidification is purely endogenous and $\ovl{s}=m(\ovl{s})$. In the $J\to\infty$ limit, one has 
\begin{gather}
    \ovl{s}=\max\{0,h_0-\avg{r}\}~~.
\end{gather}
The environment is clean if the mean respiratory investment exceeds the glycolytic drive; otherwise it is acidic. The transition occurs when $\avg{r}=h_0$, i.e. at a critical $\beta$ for which $\avg{r}(\beta)=h_0$ or at a critical carbon stress $s_{0,c}$ such that $s_{0,c}=1/\avg{r}-1$. The consumption per cell is instead given by $\min\{P,C\}$ (see (\ref{yhnbv})). At the transition, $h_0=\avg{r}$ and $P=C=\avg{|r-\avg{r}|}/2$. 

At large but finite $J$, the clean phase has stress $\ovl{s}\simeq P/[J(\avg{r}-h_0)]$, which in physical units is proportional to $K_s$; in the acidic phase, instead, $\ovl{s}\simeq h_0-\avg{r}$, which in physical units is proportional to $\rho$. Stress is therefore density-independent in the clean phase and grows linearly with the density in the acidic phase. Finally, the crossover region has width $\sqrt{P/J}\propto\sqrt{\avg{|r-\avg{r}|}/J}$ in $h_0-\avg{r}$. To summarize, a more heterogeneous population leads to a broader crossover, while (since $J=\gamma\rho/K_s$) higher density, higher effective toxicity and/or higher affinity for acid uptake make the crossover sharper without moving the transition point. 

This scenario is recapitulated in Fig. \ref{fig2}, where $p(r)$ is given by 
\begin{gather}\label{ydnwo}
    p(r)=\frac{1}{Z}\,e^{-\beta r}~~~,~~~ Z=\frac{1-e^{-\beta}}{\beta}~~,
\end{gather}
for which one can obtain a complete analytical solution (Supporting Information, Sec. \ref{yhnzz}). This distribution scans cellular metabolic strategies from respiratory-biased ($\beta<0$) to fermentation-biased ($\beta>0$), with $\beta$ controlling both $\avg{r}$ and the spread $\avg{|r-\avg{r}|}$. 

The $J\to\infty$ critical line separating the clean and acidic phases in the $(\beta,s_0)$ plane is shown in Fig. \ref{fig2}A: the acidic phase generically expands as $\beta$ increases (i.e. as cells become more fermentative). The corresponding line in the $(s_0,J)$ plane (fixed $\beta$) is vertical (Fig. \ref{fig2}B), while the crossover region shrinks as $J$ increases (dashed lines). Note how the `clean phase' is effectively absent when the remediation strength is low, i.e., for densities below the threshold for acid uptake ($K_s/\gamma$) where consumption is ineffective. The net acid output per cell is threshold-linear in $h_0-\avg{r}$ for $J\to\infty$, and finite remediation strengths lead to small corrections to this scenario (Fig. \ref{fig2}C, red lines). On the other hand, as $\avg{r}$ decreases, $P$ increases and $C$ decreases, so consumption ($U=uC$) peaks at the transition point where $\avg{r}=h_0$ (Fig. \ref{fig2}C, blue lines). Note that production is not zero in the clean phase. More precisely, since
\begin{gather}\label{hnsgv}
    U=P-\ovl{s}=P\left(1-\frac{1}{J(C-P)}\right)~~,
\end{gather}
only a fraction of order $1/J$ of the produced acid remains in the environment in the clean phase. Overflow thus occurs even when consumers effectively remediate all excreted acid. Finally, as expected, upon re-scaling $\ovl{s}$ by the crossover width $\sqrt{P/J}$, overflow lines collapse onto (\ref{laybw1}) (Fig. \ref{fig2}D). Additional results are displayed in Supporting Information, Figs \ref{jsnsm} and \ref{jsnsm1}.

Note that the threshold-linear overflow line does not point to collective behavior by itself. Consider, for instance, a homogeneous population described by $p(r)=\delta(r-r_0)$; such a population is entirely formed by producers for $r_0<h_0$ (leading to $\ovl{s}=h_0-r_0$) and entirely formed by potential consumers for $r_0>h_0$ (leading to $\ovl{s}=0$). The transition between the clean and acidic phases therefore displays a threshold-linear behavior at any remediation strength, with producers and consumers never coexisting. On the other hand, a heterogeneous population that cannot exchange acids ($J\to 0$) generates bulk stress $\ovl{s}=\ovl{s}_a+P$ that increases gradually (without threshold) with $h_0$ (Supporting Information, Fig. \ref{tskdm}). A threshold-linear overflow line is therefore found both for a homogeneous population and for a heterogeneous population that exchanges acid. In this respect, cross-feeding (Eq. (\ref{wifhb})), latent overflow in the clean phase (Eq. (\ref{hnsgv})), the maximization of acid consumption at the transition, and the smoothening of the transition with $J$ (i.e. with $\rho$) are all genuine consequences of metabolic heterogeneity and signatures of collective control of acidification.

\begin{figure*}
    \centering
\includegraphics[width=1\linewidth]{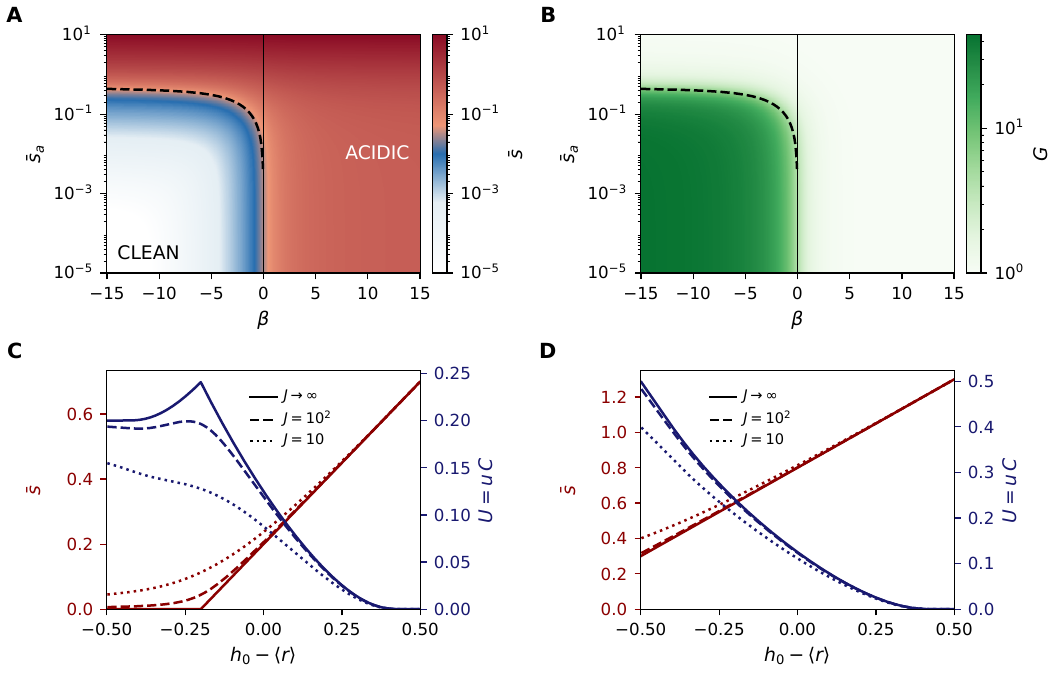}
    \caption{Open system ($\ovl{s}_a>0$), exponentially-biased population ($p(r)\sim e^{-\beta r}$), $s_0=1$. (A) Bulk acid stress $\ovl{s}$ in the $(\beta,\ovl{s}_a)$ plane for $J=10^2$. The dashed line corresponds to the $J\to\infty$ transition line $\ovl{s}_a=\avg{r}-h_0$; the vertical line at $\beta=\beta_c$ separates the regime in which the population is a net sink from that in which it is a net source. With these parameters, the external load is remediable if $\ovl{s}_a<1/2$. (B) Gain from cross-feeding (Eq. (\ref{pourw})) in the $(\beta,\ovl{s}_a)$ plane; lines are as in panel (A). (C) Bulk acid stress $\ovl{s}$ (left axis) and per-cell consumption $U\equiv uC$ (right axis) as a function of $h_0-\avg{r}$ for $s_0=1$, different values of the remediation strength $J$ and $\ovl{s}_a=0.2<1-h_0$ (that is, remediable). (D) Same as panel (C), except that $\ovl{s}_a=0.8>1-h_0$ (non-remediable).}
    \label{fig3}
\end{figure*}

\subsection{Open system ($\ovl{s}_a>0$)}

For $\ovl{s}_a>0$, i.e. when an external acid load is present, one has $\ovl{s}=\ovl{s}_a+m(\ovl{s})$; in the $J\to\infty$ limit, this leads to
\begin{gather}\label{lfghs1}
    \ovl{s}=\max\{0,\ovl{s}_a+h_0-\avg{r}\}~~,
\end{gather}
implying that the medium is clean (resp. acidic) if $\avg{r}>\ovl{s}_a+h_0$ (resp. $\avg{r}<\ovl{s}_a+h_0$). Larger loads therefore require more respiratory populations in order to be remediated (Fig. \ref{fig3}A, dashed line). Because $\avg{r}\leq 1$, a clean state ($\ovl{s}\ll\ovl{s}_a$) is achievable only if $\ovl{s}_a<1-h_0$: 
acid loads larger than $1-h_0$ are not remediable, i.e. $\ovl{s}\geq \ovl{s}_a-(1-h_0)$ even for a fully respiratory population. A second boundary separates populations that lower stress below the external load from those that don't. For $J\to\infty$, $\ovl{s}<\ovl{s}_a$ occurs if $m<0$ or $P<C$, corresponding to $\avg{r}>h_0$ independently of $\ovl{s}_a$. The separation line is therefore $\avg{r}=h_0$, i.e. $\beta=\beta_c$ (Fig. \ref{fig3}A, vertical line). Putting these two boundaries together, open systems display three regimes: (a) a low-$\beta$ clean phase in which $\ovl{s}\ll\ovl{s}_a$ (and $\avg{r}>\ovl{s}_a+h_0$); (b) a low-$\beta$ partially remediating phase with $0<\ovl{s}<\ovl{s}_a$ (and $h_0<\avg{r}<h_0+\ovl{s}_a$); and (c) a high-$\beta$ acidic phase with $\ovl{s}>\ovl{s}_a$ (and $\avg{r}<h_0$). In (a) and (b) the population is a net acid sink; in (c) it is a net acid source. Importantly, in physical units, the remediability condition $\ovl{s}_a<1-h_0$ corresponds to $\rho>s_a/[\gamma(1-h_0)]\equiv\rho_{\min}$: for $J\to\infty$, given $h_0$ (i.e. the external carbon supply) and $\gamma$, populations with densities below $\rho_{\min}$ will not remediate the external load $s_a$ independently of how they manage their metabolism.  
 
Note that Fig. \ref{fig3}A compares the transition lines for $J\to\infty$ with bulk stress computed at large but finite remediation strength. The phase diagram for $J\to\infty$ is displayed in Supporting Information, Fig. \ref{sufjj}A. On the other hand, at finite $J$ the source/sink boundary deviates from $\avg{r}=h_0$ at small enough $\ovl{s}_a$, as shown in Supporting Information, Fig. \ref{sufjj}B--D.

The gain in terms of bulk acid stress reduction due to cross-feeding can be quantified by
\begin{gather}\label{pourw} G=\frac{\ovl{s}(J\to 0)}{\ovl{s}(J)}\geq 1~~,
\end{gather}
that is, by the ratio between the stress obtained in the limit $J\to 0$ in which no cross-feeding occurs, and that obtained at remediation strength $J>0$.  Noting that $\ovl{s}(J\to 0)=\ovl{s}_a+P$ and using (\ref{kfdth}), specifically the fact that $\ovl{s}_a+P=\ovl{s}+uC$, one finds that $G=(\ovl{s}+uC)/\ovl{s}=1+uC/\ovl{s}$, i.e., using (\ref{kfdth2}),
\begin{gather}\label{ujhdn}
G=1+\frac{J\,C}{1+J\,\ovl{s}}~~.
\end{gather}
This quantity is displayed in Fig. \ref{fig3}B. 
Deep in the clean phase ($J\,\ovl{s}\ll 1$), $G\simeq 1+JC$ independently of $\ovl{s}_a$ and slowly varying with $\beta$. As the transition line is approached, $\ovl{s}$ increases and $G$ decreases. At the transition, $G\simeq 1+\sqrt{JC^2/S}$, while $G\simeq 1+C/(S-C)$ in the acidic phase, where $G\to 1$ when $S-C\gg C$. Note that cross-feeding delivers the largest gain when $J\,\ovl{s}\ll 1$, which corresponds to $s\ll K_s$ in physical units.

The consumption profile changes drastically with $\ovl{s}_a$. For $J\to\infty$, one has $U=\min\{\ovl{s}_a+P,C\}$. If $\ovl{s}_a$ is remediable, supply and capacity cross at the transition, where $\avg{r}=\ovl{s}_a+h_0$, so consumption peaks at criticality. At odds with closed systems, though, in the clean phase $U\geq\ovl{s}_a$ (Fig. \ref{fig3}C). If $\ovl{s}_a$ is non-remediable,  $S\equiv\ovl{s}_a+P$ always exceeds capacity, so $u$ is saturated ($u=1$), and consumption decreases monotonically as $h_0-\avg{r}$ increases, i.e. as the population becomes more fermentative (Fig. \ref{fig3}D). In parallel with the $\ovl{s}_a=0$ case, at large but finite $J$ the transition turns into a crossover of width $\sqrt{(\ovl{s}_a+P)/J}$ (Supporting Information, Fig. \ref{figS4S5}). 

Some aspects of the scenario described so far can be understood using a classical mean-field spin system, in which the feedbacks play the roles of the spins, acid stress mediates an all-to-all antiferromagnetic coupling between cells, and the population-level acid balance is the `magnetization' (Supporting Information, Sec. \ref{ajfhg}). The model, similar in spirit to that of Ref. \cite{Cossio2020}, clarifies that (a) the transition originates from the saturation of the consumption capacity, and (b) if producers also responded to acid levels by reducing their output, the acidic phase would effectively disappear. In other terms, overflow reflects the fact that producers are sensitive to $s_0$ but not to $s$. 

The main results for closed and open systems are summarized in physical units in Supporting Information, Tables~\ref{tab:summary} ~\ref{tab:limits} .

\subsection{Robustness}\label{Sec.Robustness}

\begin{figure*}
    \centering
\includegraphics[width=1\linewidth]{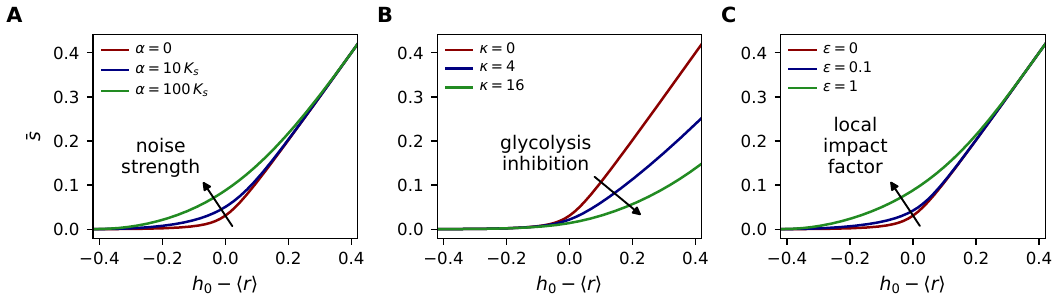}
    \caption{Robustness of the overflow line in closed systems ($\ovl{s}_a=0$) with exponentially biased population, $s_0=1$ and $J=10^2$. Each line is obtained by changing $\beta$ (i.e. $\avg{r}$). (A) Bulk acid stress versus $h_0-\avg{r}$ for Gamma-distributed sensing noise of different noise strengths $\alpha$ (in units of $K_s$). (B) Bulk acid stress $\ovl{s}$ versus $h_0-\avg{r}$ for different degrees of acid-driven glycolysis inhibition $\kappa$. Note that the $x$-axis uses $h_0$ instead of $h$. (C) Bulk acid stress $\ovl{s}$ versus $h_0-\avg{r}$ for different values of the local impact factor $\epsilon$.}
    \label{fig4}
\end{figure*}

To test the robustness of these results, we have considered three extended scenarios, namely (a) a diffusive noise affecting the way in which individual cells perceive acid stress, (b) an acid stress-dependency in the glycolytic drive, and (c) feedback-dependent (i.e. cell-dependent) stress levels. For the sake of simplicity, we will focus on closed systems ($\ovl{s}_a=0$).

For the first scenario (see the details in Supporting Information, Sec. \ref{isfgd}), we assume that, due to diffusion-limited sensing \`a la Berg-Purcell \cite{Berg1977,bialek2005physical}, i.e. with variance proportional to the mean, $u$ is a function of a cell-dependent noisy estimate of $s$ ($\hat{s}$) rather than of $s$ itself. To ensure that $\hat{s}\geq 0$, we assume that the conditional probability density $q(\hat{s}|s)$ is a Gamma distribution with mean $s$ and variance $\alpha s$, with constant $\alpha>0$ (in the same units as $s$) quantifying the noise strength. Now, the relevant uptake rate must be averaged over $q(\hat{s} | s)$ \begin{gather}
    \tilde{u}(s)=\int_0^\infty u(\hat{s})q(\hat{s}|s)d\hat{s}~~~,~~u(\hat{s})=\frac{\hat{s}}{\hat{s}+K_s}~~,
\end{gather}
and bulk stress is determined from $s=\gamma\rho m(s)$ with $m(s)=P-\tilde{u}(s)C$. Because $u$ is concave, $\tilde{u}(s)< u(s)$, implying that sensing noise reduces per-cell consumption, thereby raising the stationary stress level. For small noise ($\alpha\ll s$), a perturbative expansion around the noiseless stress level $s^*$ yields $s\simeq s^*+\alpha s_1$ with $s_1\simeq u(s^*)$, provided $\gamma\rho C u'(s^*)\gg 1$ (or, equivalently, that $JC/(1+J\ovl{s}^*)^2\gg 1$, i.e. at high remediation strengths); in this case, noise increases acid stress by $\alpha u(s)\leq\alpha$. However, the condition $\alpha\ll s$ fails in the clean phase (where $s\propto K_s$) when $K_s$ is small ($K_s\lesssim\alpha$). A slightly more refined calculation shows that sensing noise effectively decreases the affinity for acid uptake, replacing $K_s$ with
\begin{gather}
K_{s,\text{eff}}\simeq
\begin{cases}
        K_s/(1-\alpha/K_s)&\text{for $\alpha\ll K_s$}\\
\alpha/\ln(\alpha/K_s)&\text{for $\alpha\gg K_s$}
    \end{cases}~~.
\end{gather}
Accordingly, consumption becomes less efficient. The critical point (which depends only on $\avg{r}$) is, however, unaffected by this shift. On the other hand, acid stress increases by a factor of $K_{s,\text{eff}}/K_{s}$ (i.e. it increases like $K_{s,\text{eff}}$ in the clean phase), while the transition gets further smoothened as its sharpness is controlled by the effective remediation strength $J_{\text{eff}}=\gamma\rho/K_{s,\text{eff}}<J$ (so lower affinity means smoother crossover; see Fig. \ref{fig4}A and Supporting Information, Fig. \ref{ajfbb}). Note that, as long as $\hat{s}$ is unbiased and its variance vanishes with $s$, the population can reduce stress below $\alpha$ even though individual cells cannot resolve values of $s$ smaller than $\alpha$ (since $\delta s/s\sim \sqrt{\alpha s}/s=\sqrt{\alpha/s}$, so $\delta s/s<1$ if $s>\alpha$).

To model scenario (b) (Supporting Information, Sec. \ref{isfgd1}), we follow \cite{Millard2021} in assuming that acid stress inhibits carbon intake. In particular, we replace $h_0$ with $h=1/(1+s_0/K_0+s/K_a)$, or, in re-scaled units,
\begin{gather}\label{gslgy}
    h=\frac{1}{1+ s_0+\kappa \ovl{s}}~~~,~~~\kappa=\gamma\rho/K_a~~.
\end{gather}
$K_a>0$ represents the inverse-strength of glycolysis repression (lower $K_a$ or higher $\kappa$ means stronger repression). Because higher stress now implies lower glycolytic drive and hence lower acid production and lower stress, (\ref{gslgy}) induces a negative feedback loop in the model, which adds to the intrinsic one due to $u$. The system therefore maintains a unique stationary state. Moreover, both the clean phase and the transition persist, since $h=h_0$ for $\ovl{s}=0$. Repressed glycolysis, however, reduces bulk stress in the acidic phase. In particular, one finds that, at the onset of the acidic phase, one approximately has
\begin{gather}
\ovl{s}\simeq\frac{h_0-\avg{r}}{1+\kappa h_0^2}~~.
\end{gather}
The overflow line corresponding to this case is shown in Fig. \ref{fig4}B. In addition, deep on the acidic branch ($h\gg\avg{r}$) and at high stress ($\kappa s\gg 1+s_0$), the condition $\ovl{s}=h-\avg{r}$ yields $\ovl{s}\simeq\sqrt{1/\kappa}$, which in physical units corresponds to $s\sim\sqrt{\rho}$: because per-cell production decreases when stress increases, the bulk stress increases sub-linearly with the density. However, since on the acidic branch $h>\avg{r}$, $s\leq s_{\max}$ with
\begin{gather}\label{isnhs}
    s_{\max}=K_a\left(\frac{1}{\avg{r}}-1-s_0\right)~~.
\end{gather}
This limit is approached asymptotically for $\rho\to\infty$. Hence, as $\rho$ increases, one first has $s\sim\rho$ and then $s\sim\sqrt{\rho}$ before it achieves saturation at $s_{\max}$ (Supporting Information, Fig. \ref{SI_smax}).

Coming to (c) (Supporting Information, Sec. \ref{isfgd2}), we consider the case in which the acid stress experienced by each cell is influenced by its own feedback, to account for the fact that a cell importing (resp. exporting) acid is likely to feel a lower (resp. higher) level of acid stress. We assume in particular that the acid stress perceived by cell $i$ is
\begin{gather}
    s_i=s+\epsilon f_i(s_i)~~,
\end{gather}
where $f_i$ is the feedback function of cell $i$ and $\epsilon>0$ (the `local impact factor') measures how strongly a cell affects the acid level in its surroundings. (Note that $\epsilon$ and $s$ have the same units.) Producers therefore raise their local acid level according to $s_i=s+\epsilon(h_0-r_i)$, while consumers deplete acid locally according to $s_i=s-\epsilon u(s_i)(r_i-h_0)$. The latter equation has a unique solution $0<s_i\leq s$. Such a modification has a minor effect on the transition point. However, for $s_i\ll K_s$ it reduces the consumption capacity to
\begin{gather}
C_{\text{eff}}=\avg{\frac{(r-h_0)\theta(r-h_0)}{1+(\epsilon/K_s)(r-h_0)\theta(r-h_0)}}<C~~.
\end{gather}
So if the local impact factor is large ($\epsilon\gg K_s$), local acid depletion can significantly reduce consumption efficiency and therefore raise stress. This effect turns out to be more pronounced in the clean phase. On the acidic branch, consumers are depletion-limited close to the transition, which raises the stress and turns the transition into a smooth crossover. However, a consumer with spare capacity $r-h_0$ remains saturated for $\ovl{s}\gg \ovl{\epsilon}(r-h_0)$. The deep acidic branch is therefore essentially unaffected (see Fig. \ref{fig4}C). 

The overflow line found in the basic model is therefore largely preserved under each of these three types of perturbations. Ultimately, the relevant information about the interactions occurring within the population appears to be encoded more significantly in other quantities, such as the consumption profile, which is affected more strongly than the overflow line (Supporting Information, Fig. \ref{tgskj}).

\begin{figure*}
    \centering
    \includegraphics[width=1\linewidth]{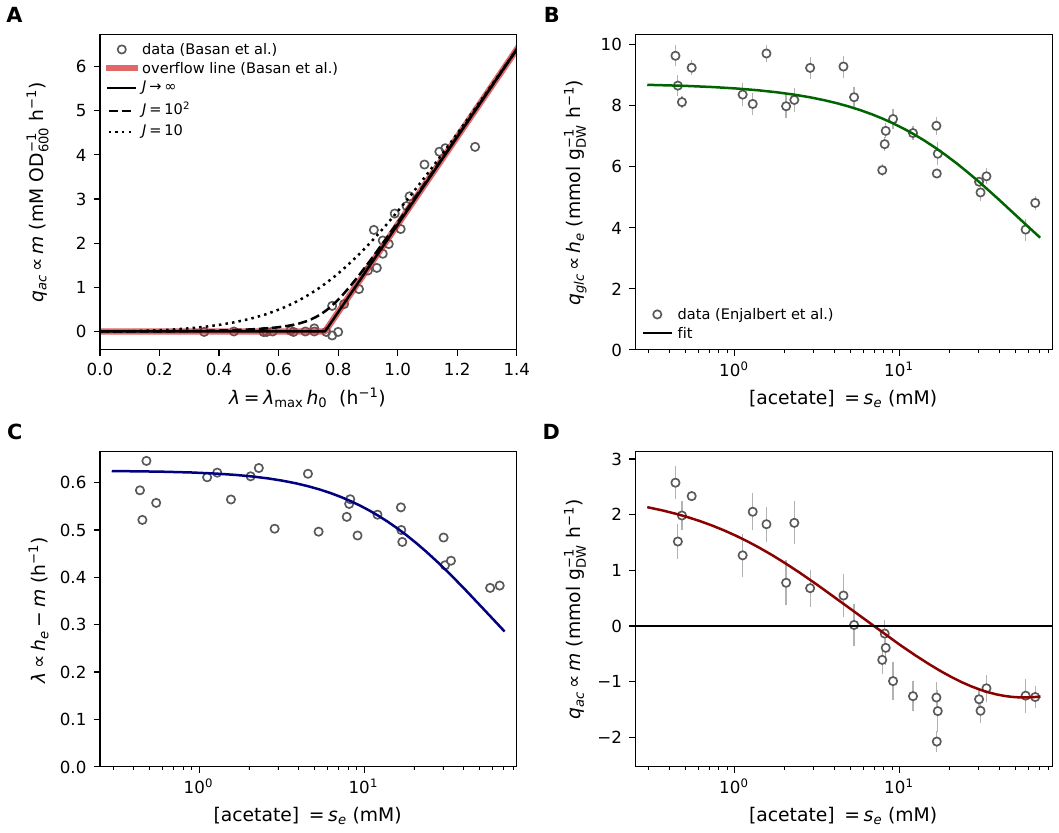}
    \caption{Comparison with experiments. (A) Acetate excretion rate versus growth rate. Circles and red line: data and fit of $q_{ac}=s_{ac}\max\{0,\lambda-\lambda_{ac}\}$ from \cite{Basan2015}. Different values of $J$ are shown. (B-D) Glucose uptake (B), growth rate (C), acetate flux (D) versus clamped acetate concentration $s_e$. Circles: data from \cite{Enjalbert2017}.}
    \label{fig5}
\end{figure*}

\subsection{Comparison with experiments}

The acetate accumulation rate ($q_{\ac}$) in \textit{E. coli} on glycolytic substrates was found experimentally to be a threshold-linear function of the growth rate $\lambda$, largely independently of the carbon source \cite{Basan2015}. In particular, it was found that
\begin{gather}\label{ujnad}
    q_{\ac}\simeq \,\max\{0,s_{\ac}(\lambda-\lambda_{\ac})\}~~,
\end{gather}
where $s_{\ac}\simeq 10$~mM OD$_{600}^{-1}$ and $\lambda_{\ac}\simeq 0.75$~h$^{-1}$. For this kind of experiment, the simplest counterpart in our model is a closed system ($s_a=0$) with glycolytic drive $h_0$, for which bulk acid stress is determined from $\ovl{s}=m(\ovl{s})$. We take the growth rate $\lambda$ to be proportional to the uptake of the primary carbon source (i.e. to the glycolytic drive); specifically, we set  $\lambda = \lambda_{\max}h_0$, where $\lambda_{\max}$ is the maximum achievable growth rate, which we set equal to $1.5$ h$^{-1}$. In addition, we identify $q_{ac}$  with the mean per-cell net acid output $m$ up to a conversion factor ($c$). For $J\to\infty$ we therefore have
\begin{gather}
    q_{\ac}\simeq\max\{0,c(h_0-\avg{r})\}~~,
\end{gather}
with $c=s_{\ac}\lambda_{\max}\simeq 15$~mM OD$_{600}^{-1}$ h$^{-1}$ and $\avg{r}=\lambda_{\ac}/\lambda_{\max}\simeq 1/2$, which fixes $\beta\simeq 0$. The control variable in this case is the carbon stress $s_0$, i.e. $h_0$. Fig. \ref{fig5}A shows empirical data along with the corresponding fit (Eq. (\ref{ujnad})) and three overflow lines for different values of $J$ (black lines). At finite $J$, the theory predicts small acid accumulation below the threshold, which turns into a crossover of width $\sqrt{P/J}$. As $J$ increases, the transition becomes sharper and, as expected, the data are optimally described in the limit $J \rightarrow \infty$ (solid line).

In \cite{Enjalbert2017}, \textit{E. coli} was grown on glucose ($15$~mM) with acetate kept fixed at concentrations between $0.1$ and $100$~mM. As the concentration of acetate increases, glucose uptake and growth rate decrease, while the acetate accumulation rate decreases and changes sign (from export to import) at about $10$~mM. The simplest way to implement this setup in our model consists in constraining bulk stress to a fixed value $s_e$, which we take to directly represent the clamped extracellular acetate concentration. $s_e$ is therefore the key variable now. 
 
Following \cite{Millard2021}, we account for acid-driven glycolysis inhibition by setting the glycolytic drive to $h$ (Eq. (\ref{gslgy})) instead of $h_0$; and we introduce an additional regulatory mechanism by assuming

that acetate reduces respiratory capacity. In particular, we replace the feedback function (\ref{dfghj}) with

\begin{gather}\label{dfghx}
    f=
    \begin{cases}
        h_e-g(s_e)\,r&\text{for $\,g(s_e)\,r<h_e$}\\
        -u(s_e)(g(s_e)\,r-h_e)&\text{for $g(s_e)\,r>h_e$}
    \end{cases}~~.
\end{gather}
where $h_e=1/(1+s_0+s_e/K_a)$ and
\begin{gather}\label{ojsgb}
    g(s)=\frac{K_g}{K_g+s}~~,
\end{gather}
with $K_g>0$ a constant. In this way, respiration is reduced for any $s_e>0$, and strongly repressed for $s_e\gg K_g$, consistent with the reduced expression of TCA-cycle genes found at high acetate levels. 
To compare with data, we start with the glucose uptake $q_{\text{glc}}$, which is bound to be proportional to the glycolytic drive $h_e$: $q_{\text{glc}}=q_{\max}h_e$, with $q_{\max}$ the largest measured glucose uptake rate. The acetate accumulation rate $q_{\text{ac}}$ is taken to be proportional to the mean per-cell acid flux $m$, i.e. $q_{\text{ac}}=c_{\text{ac}}\,m$ with $c_{\text{ac}}>0$ a constant. Finally, again following \cite{Millard2021}, we take the growth rate to be proportional to the carbon flux through respiration, i.e. $\lambda=c_\lambda(h_e-m)$ with $c_\lambda>0$ a constant. 
 
To avoid a potentially hard inference of the fitting parameters $(\beta, K_s, K_g, s_0, K_a, c_{\ac}, c_{\lambda})$ in a high-dimensional space, we proceeded as follows. We first fit the glucose uptake curves to the experimental data to determine $s_0$ and $K_a$. Then, keeping $s_0$ and $K_a$ fixed, we  evaluated initial values for $\beta$, $K_s$, $K_g$, and $c_{\ac}$ by fitting some features of $q_{\text{ac}}$, namely its behavior around the sign change and at small and large values of $s_e$. Finally, we fit the acetate excretion and the growth rate together by refining the parameters of the previous step and determining the best value for $c_\lambda$, which only enters the definition of the growth rate $\lambda$. The curves shown in Fig. \ref{fig5}B-D along with empirical data are obtained upon changing $s_e$ with fitting parameters set to $\beta\simeq-10.6$, $K_s\simeq 3.0$~mM, $K_g\simeq 55$~mM, $s_0\simeq 0.11$, $K_a\simeq 46$~mM, $c_{\ac}\simeq 74$~mmol~g$_{\mathrm{DW}}^{-1}$~h$^{-1}$ and $c_\lambda\simeq 0.72$~h$^{-1}$. 

The model reproduces the behavior of the glucose uptake and growth rate over the whole range of values of $s_e$, and captures the sign-change of $q_\ac$. Note that the population in this experiment is inferred to be strongly respiratory, as $\beta\simeq-10$ means $\langle r\rangle\simeq0.9$.

\begin{figure*}
    \centering
\includegraphics[width=1\linewidth]{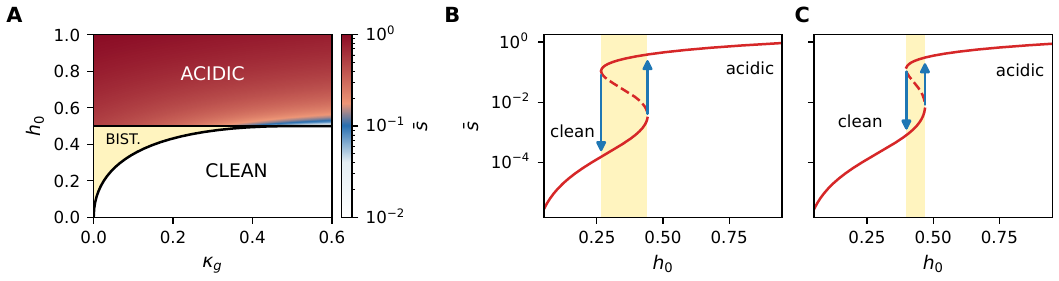}
    \caption{Bistability and hysteresis induced by repression of respiration in a closed system ($\ovl{s}_a=0$), $\beta=0$. (A) Phase diagram (for $J\to\infty$ or high remediation strength) in the $(\kappa_g,h_0)$ plane. Clean and acidic solutions coexist in the shaded (bistable) phase. (B) Acid stress $\ovl{s}$ versus glycolytic drive $h_0$ for $J=10^3$ and $\kappa_g=0.05$. Continuous lines denote stable branches, the dashed line denotes the unstable branch. The shaded area represents the window of bistability in which the two solutions coexist. (C) Same as (B) but for $\kappa_g=0.15$: the bistability window shrinks.}
    \label{fig6}
\end{figure*}

\subsection{Acid-driven inhibition of respiration leads to bistability and hysteresis}\label{SEC.Hysteresis}

The respiration repression mechanism introduced in the previous section based on \cite{Enjalbert2017} to model {\it E. coli} response at high acid stress is fundamentally different from both the uptake regulation encoded in $u$ and the glycolysis inhibition encoded in $h$. While both the latter implement negative feedback loops that tend to stabilize stress levels, respiration repression drives a positive feedback loop: high stress implies reduced respiratory capacity, which implies that fermentation becomes more favorable, thereby increasing acid production and acid stress. This mechanism is however not active if the stress level is clamped, as in the cases discussed by \cite{Enjalbert2017,Millard2021,Millard2023}. We will now show that, if it is active, it can induce bistability and hysteresis in our system (see \cite{ozbudak2004multistability} for a different example of positive-feedback induced multistability in bacterial metabolism). We emphasize that we are addressing a purely theoretical scenario; we are unfortunately not aware of experiments where hysteresis in environmental acid levels has been observed.

We focus for simplicity on a closed system ($\ovl{s}_a=0$) and consider the feedback function
\begin{gather}\label{dfghxx}
f=
\begin{cases}
h_0-g(s)\,r&\text{if $\,g(s)\,r<h_0$}\\
-u(s)(g(s)\,r-h_0)&\text{if $g(s)\,r>h_0$}
    \end{cases}~~,
\end{gather}
where $g(s)$ is given by (\ref{ojsgb}) or, in re-scaled form, by
\begin{gather}
    g(\ovl{s})=\frac{1}{1+\ovl{s}/\kappa_g}~~~,~~~\kappa_g=K_g/(\gamma\rho)~~.
\end{gather}
(Note that, in order to isolate the role of respiration repression, compared to (\ref{dfghx}) we replace $h$ with $h_0$, i.e. set $K_a\to\infty$.) That bistability is possible can be seen directly from the fact that, taking $\beta=0$ (or $p(r)=1$) for simplicity, the bulk acid stress is determined self-consistently from $\ovl{s}=m(\ovl{s})$, where ($\ovl{h}=h_0/g(\ovl{s})$; Supporting Information, Sec. \ref{ymdwl})
\begin{gather}
m(\ovl{s})=g(\ovl{s})\left[P(\ovl{h})-u(J\,\ovl{s})C(\ovl{h})\right]~~,\\
P(\ovl{h})=\frac{\ovl{h}^2}{2}~~~,~~~ C(\ovl{h})=\frac{(1-\ovl{h})^2}{2}~~.
\end{gather}
As soon as $C\neq 0$ (that is, for $\ovl{s}<\kappa_g(1/h_0-1)$), the equation $\ovl{s}=m(\ovl{s})$ is cubic in $\ovl{s}$, i.e. it admits up to three solutions. 

The bistability issue is analyzed in Supporting Information, Sec. \ref{ymdwl} and Fig. \ref{vvvnm}. It turns out that, in the limit $J\to\infty$, the system behaves as the base model if $\kappa_g\geq \avg{r}$, i.e. when acid-driven repression of respiration is weak.  Specifically, the medium is monostable clean for $\avg{r}>h_0$ and monostable acidic for $\avg{r}<h_0$, with a continuous transition at $h_0=\avg{r}$. For strong repression ($\kappa_g<\avg{r}$), instead, one finds a clean phase for $h_0<2\sqrt{\kappa_g\avg{r}}-\kappa_g$ and an acidic phase for $h_0>\avg{r}$; two stable states therefore coexist for
\begin{gather}\label{tfgbv}
    2\sqrt{\kappa_g\avg{r}}-\kappa_g<h_0<\avg{r}~~.
\end{gather}
(Note that $\avg{r}>2\sqrt{\kappa_g\avg{r}}-\kappa_g$ since $\avg{r}-2\sqrt{\kappa_g\avg{r}}+\kappa_g=(\sqrt{\avg{r}}-\sqrt{\kappa_g})^2>0$.) The phase structure is shown in Fig. \ref{fig6}A. In the bistability window, the state of the population depends on its history. If $h_0$ increases (i.e. if carbon stress decreases), the medium remains clean ($\ovl{s}\simeq 0$) until $h_0=\avg{r}$, at which point $\ovl{s}$ jumps discontinuously to the acidic solution. Further increases of $h_0$ keep the medium acidic. If one reverts and starts decreasing $h_0$, the medium stays acidic until $h_0=2\sqrt{\kappa_g\avg{r}}-\kappa_g$, at which point $\ovl{s}$ jumps discontinuously to the clean state, and remains there upon further decreasing $h_0$. The continuous, threshold-linear transition that characterized the base model is therefore replaced by a discontinuous transition with hysteresis, as displayed in Fig. \ref{fig6}B--C for $J\gg 1$. 

In physical units, the strong repression condition $\kappa_g<\avg{r}$ becomes $K_g<\gamma\rho\avg{r}$, implying that bistability is favored by high density and high toxicity. In the case of the experiments with clamped acid levels of \cite{Millard2021}, bistability is excluded by construction since acetate levels are fixed from the outside. Observing bistability would require a population that self-regulates its acetate level to a stationary state. Since acid tends to accumulate in time in batch cultures, this can possibly occur in a chemostat from which acid is continuously removed, provided glucose concentration can be increased or decreased at rate slower than the acid relaxation rate.

\section{Discussion}

Empirical data suggest that overflow can be usefully analyzed along two complementary directions: one that interpolates between cell-autonomous decisions \cite{deGroot2020} and cooperative \cite{Pfeiffer2001} or collective effects \cite{Narayanankutty2025}; and the other that interpolates between optimality \cite{bruggeman2020searching} and heterogeneity \cite{ackermann2015functional,baldazzi2023resource,wang2025overflow}. This paper focuses entirely on the `collective' and `heterogeneity' sides. We studied how a population of cells employing different metabolic strategies can self-regulate the acidity of its environment when acid excreted by fermenting cells can be imported and processed by respiring ones. Our main result is that, within a minimal, solvable mean-field model, the environment shared by cells can be found in two states, clean or acidic, separated by a crossover region. The location of the crossover only depends on a single population-level quantity (the mean respiratory investment relative to the glycolytic drive), while the sharpness of the crossover (i.e. the size of the crossover window), the amount of acid trafficking, the bulk stress in the clean phase, and the emergent rate at which stress is buffered by the population all depend on (a) the density of the population, (b) the affinity of the cellular uptake system for acid, and (c) the magnitude of cell-to-cell variability in metabolic strategies. 

In the limit of high density or high affinity (i.e. high remediation strength), the crossover turns into a transition described by a threshold-linear function, similar to the `acetate line' observed experimentally in {\it E. coli} \cite{Basan2015} as well as in multiple other microbial systems, and in cancer cells \cite{Vazquez2017book}. We argue, however, that the acetate line by itself cannot distinguish between homogeneous and heterogeneous populations, as it can be found in both a homogeneous population and a heterogeneous population that exchanges acid. A heterogeneous population is instead characterized by (i) latent overflow in the clean phase, (ii) density-dependence of e.g. bulk acid stress in the clean phase, (iii) much faster relaxation rates in the clean phase compared to the acidic phase, and (iv) the fact that remediating an external acid load is only possible for high enough density. Overall, this suggests that environment engineering by populations of cells is a quorum-like collective property that might be probed e.g. via mass spectrometry or quantitative single-cell fluorescence microscopy \cite{Nikolic2013,Wolfsberg2018,Rosenthal2018,FerreroFernandez2025}, possibly aided by statistical inference tools \cite{Onesto2023}.

The picture we derive is robust to sensing noise, stress-induced glycolysis inhibition, and feedback-dependent local stress levels (i.e. local acid depletion for consumers). Other data-inspired modifications, such as leaving an idle part of the fermentative capacity (for producers) or of the respiratory capacity (for consumers), would only alter results at a quantitative level, for instance by modulating the level of acidification in the acidic regime. On the other hand, repression of respiration can bring significant qualitative changes, as it opens the way to the coexistence of clean and acidic solutions at high density and/or high acid toxicity. In such conditions, the transition from one phase to the other becomes discontinuous and the system hysteretic. 

Our model has several limitations, three of which are, in our view, particularly outstanding. In first place, we assume that metabolic strategies evolve on much longer timescales compared to the bulk acid stress, while uptake responds instantaneously to the latter. This can become particularly problematic at high remediation strengths and high densities in the clean phase, where $\ovl{s}$ relaxes at rate approximately given, in physical units, by $\chi\rho C/K_s$. In such a case, a more refined dynamical description of the uptake process is likely necessary. Secondly, we have assumed that $p(r)$ is prescribed rather than, say, being the result of an optimization process \cite{Muntoni2022,Muntoni2023}, and independent of both $s_0$ and $s$. While this is a useful approximation, it will not be able to capture certain features observed in data, such as the down-regulation of respiration with increased carbon uptake fluxes \cite{Basan2015}. Third, our model lacks spatial structure. While we do not expect local fluctuations of acid levels beyond the simple cases we probed here to alter the qualitative phase structure of the model, spatial correlations would likely add a layer of complexity to the phenomenology of the different phases. Recent data-driven theoretical work indeed suggests a close relationship between overflow (in terms of acid spillover in the medium) and inter-cellular networks of acid exchange in spatially distributed populations, with the networks achieving the maximum size at the transition point \cite{latoski2025cross}. In addition, spatial ingredients would be essential to model systems like colonies, biofilms or tumors, for which mean-field approximations are too crude.

Besides its connection to empirical data, the scenario we present also connects to recent theoretical work  on metabolic exchanges in spatially structured populations. The clean-acidic transition we describe analytically in fact parallels that found computationally in \cite{Narayanankutty2025} by maximum-entropy sampling of diffusion-coupled metabolic networks. Bistability might provide a further point of comparison. In the model of \cite{Cossio2017}, re-cycling of overflow products by non-aberrant cells makes the spread of a Warburg-like phenotype bistable in a spatially organized population. This effect, which disappears in the mean-field version of the model, is ultimately driven by random fluctuations in the numbers of cells in each subpopulation. In the base model we discuss here, the negative feedback through $u$ ensures that the stationary state is unique. Bistability appears instead when acid represses respiration, which establishes a positive feedback loop that operates already at the mean-field level. These alternative routes to bistability (one driven by spatial fluctuations, the other by regulation) are not mutually exclusive. Their interplay in spatially structured systems might be worth further exploration. More broadly, our work suggests, once more, that tools from statistical physics may prove useful in describing collective phases in interacting populations \cite{Tikhonov2017,Advani2018}.

\section*{Acknowledgments}
This project has been supported by funding from the 2021 first FIS
(Fondo Italiano per la Scienza) funding scheme (FIS783 - SMaC -
Statistical Mechanics and Complexity) of the Italian MUR (Ministry of University and Research).

ADM acknowledges support from the European REA, Marie Skłodowska-Curie Actions, grant agreement no. 101131463 (SIMBAD).

\section*{Data availability}
Empirical data are publicly available \cite{Basan2015,Millard2021,Enjalbert2017}; code that reproduces all figures, together with empirical data used in Fig.~\ref{fig5}, is available at \url{https://github.com/DanieleCarichini/Acid_collective_control}.

\section*{Conflicts of Interest}
The authors declare no conflicts of interest.

\section*{AI Use Disclosure}
Claude Opus 5.5 (Anthropic) was used to revise the code and the text of the article, and to draw Fig.~\ref{fig1}B from a sketch by the authors. The authors checked all output and take full responsibility for the content.

\bibliography{references}

\clearpage

\section*{Collective control of acidification in metabolically heterogeneous cell populations\\~\\
Supporting information}

\makeatletter
\renewcommand{\p@section}{}
\renewcommand{\thesubsection}{S\arabic{subsection}}
\renewcommand{\p@subsection}{}
\makeatother
\renewcommand\theequation{S\arabic{equation}}
\renewcommand\thefigure{S\arabic{figure}}
\renewcommand{\thepage}{S\arabic{page}}
\setcounter{equation}{0}
\setcounter{figure}{0}
\setcounter{page}{1}

\subsection{Uniqueness of the steady state}\label{jsnfb}

For any $p(r)$ and fixed $s_0$, one has
\begin{gather}
\avg{f}\equiv m(\ovl{s})=P-u(J\,\ovl{s})C~~,\\
P=\avg{(h_0-r)\theta(h_0-r)}~~,\\
C=\avg{(r-h_0)\theta(r-h_0)}~~,
\end{gather}
where 
\begin{gather}
\avg{\cdots}=\int_0^1(\cdots)p(r)\,dr~~.
\end{gather}

Note that both $P$ and $C$ only depend on $s_0$, not on $\ovl{s}$. Denoting by $S=\ovl{s}_a+P$ the total acid supply per cell, the self-consistency condition for $\ovl{s}$ reads
\begin{gather}
    \ovl{s}=\ovl{s}_a+m(\ovl{s})~~,
\end{gather}
i.e.
\begin{gather}\label{oudms}
    \ovl{s}=S-u(J\,\ovl{s})C~~,
\end{gather}
or, equivalently,
\begin{gather}\label{cffgh}
J\,\ovl{s}^2+[1-J(S-C)]\ovl{s}-S=0~~.
\end{gather}
The only physical (positive) solution of (\ref{cffgh}) is 
\begin{gather}\label{udbnw}
\ovl{s}=\frac{1}{2}\left[\Delta-\frac{1}{J}+\sqrt{\left(\Delta-\frac{1}{J}\right)^2+\frac{4S}{J}}\right]~~,
\end{gather}
where $\Delta\equiv S-C$ is the supply-capacity imbalance. For each $s_0$, the population therefore generates a unique stationary bulk stress $\ovl{s}$. %

\subsection{Linear stability analysis}\label{atkcn}

Starting from
\begin{gather}\label{hytqo}
\dot{\ovl{s}}=\ovl{s}_a+m(\ovl{s})-\ovl{s}~~,
\end{gather}
we replace $\ovl{s}$ with $\ovl{s}+\delta\ovl{s}$, with $\delta\ovl{s}$ a small perturbation. Using $m(\ovl{s}+\delta\ovl{s})\simeq m(\ovl{s})+m'\,\delta\ovl{s}$ and using (\ref{hytqo}), one finds
\begin{eqnarray}\label{gsjbh}
    \frac{d}{dt}\delta\ovl{s}&=&(m'-1)\delta\ovl{s}\\
    &=&-(1+u'C)\delta\ovl{s}~~,
\end{eqnarray}
where $u=J\,\ovl{s}/(1+J\,\ovl{s})$. Therefore $\frac{d}{dt}\delta \ovl{s}=-\Gamma\,\delta \ovl{s}$ with
\begin{gather}
\Gamma=1+\frac{JC}{(1+J\,\ovl{s})^2}~~.
\end{gather}
Note that $\ovl{s}=\ovl{s}_a+m(\ovl{s})$ implies
\begin{gather}
    \frac{d\ovl{s}}{d\ovl{s}_a}=1+m'\frac{d\ovl{s}}{d\ovl{s}_a}~~,
\end{gather}
that is,
\begin{gather}
    \frac{d\ovl{s}}{d\ovl{s}_a}=\frac{1}{1-m'}=\frac{1}{\Gamma}~~.
\end{gather}
Any $C>0$ therefore gives $\frac{d\ovl{s}}{d\ovl{s}_a}<1$, implying that the population remediates additional external acid.

\subsection{Emergent acid stress}\label{yahhd}

For $J\to\infty$ (i.e. when $u\to 1$ for any $\ovl{s}>0$) the right-hand-side of (\ref{udbnw}) tends to $\frac{1}{2}(\Delta+|\Delta|)$; therefore
\begin{gather}\label{hdtwg1}
    \ovl{s}=\max\{0,\ovl{s}_a+h_0-\avg{r}\}\equiv\max\{0,S-C\}~~,
\end{gather}
where we used the fact that $P-C=h_0-\avg{r}$.

For large but finite $J$, the right-hand side of (\ref{udbnw}) depends on the sign of $\Delta$. Defining $D=\Delta-1/J$, (\ref{udbnw}) reads
\begin{gather}
\ovl{s}=\frac{1}{2}\left(D+\sqrt{D^2+4S/J}\right)~~.
\end{gather}
Assuming $D^2\gg 4S/J$ (or $J\gg S/D^2$), one can Taylor-expand the square root; to first-order, this yields
\begin{gather}
\ovl{s}\simeq\frac{1}{2}(D+|D|)+\frac{S}{J|D|}~~.
\end{gather}
For $\Delta>0$ (i.e. when supply exceeds capacity) and $J\gg 1/\Delta$, 
\begin{multline}
\ovl{s}\simeq D+\frac{S}{JD}=\Delta-\frac{1}{J}+\frac{S}{J\Delta-1}\\
\simeq \Delta\equiv S-C~~.
\end{multline}
This corresponds to the high-stress branch: consumption is saturated and excess production accumulates in the medium. As a result, the bulk acid stress is proportional to the supply-capacity imbalance. For $\Delta<0$ (i.e. when capacity exceeds supply), $D=-|\Delta|-1/J<0$, so  
\begin{gather}
\ovl{s}\simeq\frac{S}{J|D|}\simeq\frac{S}{J|\Delta|}=\frac{1}{J}\frac{S}{C-S}~~.
\end{gather}
If $J\gg 1/|\Delta|$,  stress is of order $1/J$. This corresponds to the low-stress branch: consumption ($U=uC$) matches supply almost perfectly and the resulting medium is clean. Finally, for $JS\gg 1$ and $\Delta=0$, i.e. at the transition, (\ref{udbnw}) yields (note that, at the transition, $S=C\leq 1-h_0$)
\begin{gather}
\ovl{s}\simeq -\frac{1}{2J}+\sqrt{\frac{S}{J}}\simeq\sqrt{\frac{S}{J}}~~.
\end{gather}
(On the other hand, for $JS\ll 1$ one gets $\ovl{s}\simeq S$: uptake is too weak and cross-feeding is ineffective.) 

The expansion holds as long as
\begin{gather}
|\Delta-1/J|\gg \sqrt{S/J}~~.
\end{gather}
The transition window therefore shrinks as $1/\sqrt{J}$, implying that the crossover gets sharper and sharper as $J$ increases. Letting $z=(\Delta-1/J)/\sqrt{S/J}$ (i.e. rescaling the supply-capacity imbalance with $w=\sqrt{S/J}$), one can indeed re-cast (\ref{udbnw}) in the exact scaling form
\begin{gather}
\frac{\ovl{s}}{\sqrt{S/J}}=\frac{1}{2}\left(z+\sqrt{z^2+4}\right)~~.
\end{gather}
The scaling reported in the main text corresponds to $J\gg 1/w$.

\subsection{Exponentially-biased metabolism}\label{yhnzz}

For $p(r)=e^{-\beta r}/Z$ one has
\begin{gather}
\avg{r}=-\frac{d}{d\beta}\ln Z=\frac{1-e^{-\beta}(1+\beta)}{\beta^2 Z}~~,\\
\avg{|r-\avg{r}|}=2\,\frac{e^{-\beta\avg{r}}+\beta\avg{r}-1}{\beta^2 Z}~~,\\
P=\avg{(h_0-r)\theta(h_0-r)}=\frac{e^{-\beta h_0}+\beta h_0-1}{\beta^2 Z}~~,\label{yhnal}
\end{gather}
and
\begin{multline}
C=\avg{(r-h_0)\theta(r-h_0)}\\=\frac{e^{-\beta h_0}}{\beta^2 Z}\left[1-e^{-\beta(1-h_0)}\left(1+\beta(1-h_0)\right)\right]~~.\label{yhnal2}
\end{multline}
All relevant quantities can be expressed in terms of the above. For instance, the acid stress level on the high-stress branch is given by
\begin{gather}
    \ovl{s}=\ovl{s}_a+P-C~~.
\end{gather}

\subsection{Statistical-mechanics formulation of the base model}\label{ajfhg}

The collective character of the model we propose can be made explicit by an analogy with a statistical mechanical mean-field model in which the feedbacks $f_i$ of $N$ cells ($i=1,\ldots,N$) constitute the degrees of freedom and the acid level mediates the interactions between them. 
In short, we assume that each cell tends to align its feedback $f_i$ to an effective field given by
\begin{gather}
    h_{\text{eff}}=h_0-H\ovl{s}=h_0-H(\ovl{s}_a+m)~~,
\end{gather}
where $m=(1/N)\sum_i f_i$ and $H>0$ measures the sensitivity of cells to acid (in physical units, $H=b\gamma\rho$ with $b>0$ the response per unit stress). In short, a large positive (resp. negative) $h_{\text{eff}}$ favors production i.e. $f_i>0$ (resp. consumption i.e. $f_i<0$). The energy function reads
\begin{equation}\label{qidgv}
    E=\sum_i\left[\frac{a}{2}f_i^2-(h_0-H\ovl{s}_a)f_i\right]+\frac{HN}{2}m^2
\end{equation}
where $a>0$ is a constant. The first term in (\ref{qidgv}) represents a cost associated with large feedbacks (independent of whether they are positive or negative); the second term says that production is favored if $h_0$ is large (i.e. if carbon stress is low) while consumption is favored if the external load is large; the third term corresponds to an anti-ferromagnetic all-to-all coupling that penalizes any production-consumption imbalance. Note that $E$ is such that $\frac{\partial E}{\partial f_i}=af_i-h_{\text{eff}}$. We assume that feedback configurations $\{f_i\}$ are sampled according to $p(\{f_i\})\propto e^{-E/T}$, with $T>0$ a parameter that regulates the spread of $f_i$s.

If $f_i$ can vary from $-\infty$ to $+\infty$, one can write $f_i=m+\epsilon_i$ with $\sum_i\epsilon_i=0$ to re-cast the energy in the form
\begin{gather}\label{lahsg}
E(m)=\frac{a}{2}\sum_i \epsilon_i^2+\frac{N(a+H)}{2}(m-m^*)^2+\text{constant}~~,
\end{gather}
where 
\begin{gather}\label{porkv}
m^*=\frac{h_0-H\ovl{s}_a}{a+H}~~.
\end{gather}
(\ref{lahsg}) is a positive-definite quadratic form and hence has a unique minimum, while $m$ is Gaussian ($P(m)\sim e^{-E(m)/T}$) with mean $\avg{m}=m^*$ and variance $\sigma^2_m=T/(N(a+H))$. In turn, the stationary stress is given by
\begin{gather}
\ovl{s}=\ovl{s}_a+m^*=\frac{a\ovl{s}_a+h_0}{a+H}~~.
\end{gather}
One sees that, in this approximation, (i) $\ovl{s}$ decreases as $s_0$ increases; (ii) the population remediates a fixed fraction $H/(a+H)$ of the external load; (iii) interactions ($H>0$) reduce fluctuations of the collectively generated stress. A consequence of (iii) is that the gain in stress relative to non-interacting cells ($H=0$) is
\begin{gather}
G=\frac{a+H}{a}=1+\frac{H}{a}~~.
\end{gather}
Hence $H/a$ in this model plays the role of $J C$ in the base model. In this respect, the solution just obtained corresponds to the clean phase in which bulk acid stress is small ($\sim 1/H$).

To make better contact with the base model, one can assume that feedbacks are bounded: $-F_c<f_i<F_p$ (corresponding to maximal consumption $F_c>0$ and maximal production $F_p>0$). In this case, the mean-field model is solved by truncating the Gaussian distribution 
\begin{gather}\label{unhgv}
p(f)\sim e^{-(af^2/2-h_{\text{eff}}f)/T}
\end{gather}
at the allowed boundaries for $f$. The self-consistency equation for $\ovl{s}$ reads
\begin{gather}\label{ujhgs}
\ovl{s}=\ovl{s}_a+M(h_{\text{eff}})~~,\\
M(h_{\text{eff}})=\frac{h_{\text{eff}}}{a}+\sqrt{\frac{2T}{\pi a}}\frac{e^{-y^2/2}-e^{-z^2/2}}{\text{erf}(z/\sqrt{2})-\text{erf}(y/\sqrt{2})}~~\\
y=-\sqrt{\frac{a}{T}}(h_{\text{eff}}/a+F_c)~~,\\
z=-\sqrt{\frac{a}{T}}(h_{\text{eff}}/a-F_p)~~.
\end{gather}
For $T\to\infty$, (\ref{unhgv}) is uniform over $[-F_c,F_p]$, $m=(F_p-F_c)/2$ and cells do not respond to acid (so that $\ovl{s}=\ovl{s}_a$ if $F_p=F_c$). For $T\to 0$, instead, all cells set $f=f^*$ with
\begin{gather}
    f^*=\begin{cases}
        -F_c&\text{if $h_{\text{eff}}/a\leq -F_c$}\\
h_{\text{eff}}/a&\text{if $-F_c<h_{\text{eff}}/a<F_p$}\\
F_p&\text{if $h_{\text{eff}}/a\geq F_p$}
    \end{cases}~~.
\end{gather}
In other terms, each cell sets its feedback to $h_{\text{eff}}/a$ unless this quantity exceeds the bounds, in which case it sets $f$ to $-F_c$ or $F_p$. This leads back to Eq. (\ref{porkv}) for $f^*=h_{\text{eff}}/a$. The solution of (\ref{ujhgs}) is again unique for any $T>0$ and $H>0$ finite. 

For $H\to\infty$ (i.e. in the strong-coupling regime, in view of the equivalence between $H/a$ and $JC$), the condition $\ovl{s}=\ovl{s}_a+M$ for $\ovl{s}\to 0$ is only feasible if $\ovl{s}_a<F_c$, otherwise consumption saturates, $M\to -F_c$ and the extra load stays in the medium. Hence bulk acid stress is given by
\begin{gather}\label{lfghs}
    \ovl{s}=\max\{0,\ovl{s}_a-F_c\}~~.
\end{gather}
Note that (\ref{lfghs}) coincides with the bulk stress of an open system ($\ovl{s}=\max\{0,\ovl{s}_a+h_0-\avg{r}\}$) for $F_c=1-h_0$ and $\avg{r}=1$. This recovers the remediability condition $\ovl{s}_a<1-h_0$. As in the base model, this transition is not associated with a symmetry breaking but with the saturation of a finite per-cell consumption capacity. 

The point where this statistical mechanics model most departs from the base model can be seen clearly when $\ovl{s}_a\to 0$ (closed system). In this limit, the transition disappears and the medium is always clean ($\ovl{s}=0$) for $H\to\infty$. The origin of the difference between the base model and the statistical mechanics analogue is especially instructive. In the base model, production is insensitive to acid stress (i.e. only the feedback function of consumers depends on $s$); in such conditions, a clean state is possible only if consumption capacity exceeds production. In the statistical mechanics approximation just discussed, all cells respond to acid stress, including producers. In particular, producers reduce $f$ when $s$ increases; this makes it possible for the population to always match consumption to production. The statistical mechanics version therefore describes a `cooperative' population whose metabolic strategies collectively shift toward respiration/consumption when acid stress increases. One might thus say that the threshold-linear transition found in the closed system for the base model ultimately reflects the fact that cellular response to stress is non-adaptive, at least on the side of producers.

\subsection{Sensing noise}\label{isfgd}

We assume that the acid uptake of a cell depends on a noisy estimate of $s$ ($\hat{s}$), obtained by integrating over an extended sensing time window and maintained over sufficiently long times. For diffusion-limited (Berg-Purcell) sensing, the variance of $\hat{s}$ is proportional to its mean and inversely proportional to the integration timescale $\tau$. (We are therefore implicitly saying that $\tau$ is intermediate between the fast timescale over which acid stress equilibrates and the long timescale over which cellular regulation occurs.) To ensure that $\hat{s}\geq 0$, we furthermore assume that $\hat{s}$ is Gamma-distributed with mean $s$ and variance $\alpha s$, with constant $\alpha>0$. 
The average uptake rate therefore becomes
\begin{gather}
\tilde{u}(s)=\int_0^\infty u(\hat{s})q(\hat{s}|s)d\hat{s}~~~,~~~u(\hat{s})=\frac{\hat{s}}{\hat{s}+K_s}~~.
\end{gather}
Using the facts that $u=1-K_s/(\hat{s}+K_s)$ and
\begin{gather}
\int_0^\infty e^{-t(\hat{s}+K_s)/K_s}dt=\frac{K_s}{\hat{s}+K_s}~~,
\end{gather}
one gets
\begin{gather}
\tilde{u}(s)=1-\int_0^\infty dt\,e^{-t}\int_0^\infty d\hat{s}\,q(\hat{s}|s)\,e^{-\hat{s}t/K_s}~~.
\end{gather}
The integral over $\hat{s}$ is the Laplace transform of $q$, i.e. 
\begin{gather}
\int_0^\infty q(\hat{s}|s)\,e^{-\lambda \hat{s}}d\hat{s}=(1+\alpha\lambda)^{-s/\alpha}
\end{gather}
calculated for $\lambda=t/K_s$. Hence 
\begin{gather}\label{tgbnm}
\tilde{u}(s)=1-\int_0^\infty\left(1+\frac{\alpha t}{K_s}\right)^{-s/\alpha}e^{-t}\,dt~~.
\end{gather}
Because $u$ is concave, by Jensen's inequality $\tilde{u}<u$, implying that noise reduces uptake efficiency. The self-consistency condition now reads
\begin{gather}\label{hsrfo}
    s=\gamma\rho[P-\tilde{u}(s)C]~~,
\end{gather}
or, in re-scaled units,
\begin{gather}\label{hsrfo2}
    \ovl{s}=P-\tilde{u}(J\,\ovl{s})C~~,\\
    \tilde{u}(J\,\ovl{s})=1-\int_0^\infty\left(1+a t\right)^{-J\ovl{s}/a}e^{-t}\,dt~~,\label{oaftg}
\end{gather}
where $a=\alpha/K_s$ and we used $s/K_s=J\ovl{s}$. (One can check that (\ref{oaftg}) reduces to $J\ovl{s}/(1+J\ovl{s})$ for $a\to 0$.) Since the right-hand side of (\ref{hsrfo2}) decreases with $s$, the steady state is unique.

For $\alpha\ll s$ (i.e. if the noise is weak), one can expand $u$ to second order around $s$ to obtain
\begin{gather}
    \tilde{u}(s)\simeq u(s)+\frac{\alpha s}{2}\,u''(s)\equiv u(s)-\alpha v(s)~~,\\
    v(s)=\frac{sK_s}{(s+K_s)^3}~~.
\end{gather}
Setting $s=s^*+\alpha s_1$ in (\ref{hsrfo}) with $s^*$ the noiseless solution, and expanding it to first order in $\alpha$, one gets
\begin{gather}
    s_1=\frac{\gamma\rho C v(s^*)}{1+\gamma\rho C u'(s^*)}>0~~.
\end{gather}
In other terms, sensing noise raises the bulk acid stress (as expected). However, when cross-feeding is efficient, i.e. when $\gamma\rho C u'\gg 1$, $s_1\simeq v(s^*)/u'(s^*)=u(s^*)$. In this case, bulk stress only increases by a quantity $\alpha u(s^*)\leq\alpha$, in spite of the fact that individual cells cannot resolve stress levels smaller than $\alpha$: the population as a collective thus outperforms individual cells.

For strong noise or low stress ($\alpha\gg s$) the expansion just discussed breaks down. One can however expand (\ref{tgbnm}) to first-order in $s/\alpha\ll 1$ using the fact that
\begin{multline}
    \left(1+\frac{\alpha t}{K_s}\right)^{-s/\alpha}=e^{-\frac{s}{\alpha}\ln\left(1+\frac{\alpha t}{K_s}\right)}\\
    \simeq 1-\frac{s}{\alpha}\ln\left(1+\frac{\alpha t}{K_s}\right)
\end{multline}
to obtain
\begin{gather}
    \tilde{u}(s)\simeq \frac{s}{\alpha}\,\sigma\left(\frac{\alpha}{K_s}\right)~~,
\end{gather}
where
\begin{gather}
\sigma(x)=\int_0^\infty\ln(1+xt)\,e^{-t}\,dt~~.
\end{gather}
$\tilde{u}$ is therefore linear in $s$, and $K_s$ is replaced by an  ``effective $K_s$'' (i.e. $\tilde{u}\simeq s/K_{s,\text{eff}}$) given by
\begin{gather}
K_{s,\text{eff}}=\frac{\alpha}{\sigma(\alpha/K_s)}~~.
\end{gather}
Note that $\sigma(x)\simeq x-x^2$ for $x\ll 1$ (i.e. for small $\alpha$ or weak noise), while $\sigma(x)\simeq \ln x$ for $x\gg 1$ (i.e. for large $\alpha$ or strong noise). Therefore,
\begin{gather}
K_{s,\text{eff}}\simeq\begin{cases}
        K_s/(1-\alpha/K_s)&\text{for $\alpha\ll K_s$}\\
\alpha/\ln(\alpha/K_s)&\text{for $\alpha\gg K_s$}
    \end{cases}~~.
\end{gather}
The remediation strength likewise changes to the effective value $J_{\text{eff}}=\gamma\rho/K_{s,\text{eff}}$. In analogy with the clean phase of the noiseless model, where $\ovl{s}\sim 1/J$ i.e. $s\simeq K_s$, one now has $s\sim K_{s,\text{eff}}$. Sensing noise therefore increases the physical stress in the clean phase by a factor $K_{s,\text{eff}}/K_s$.

\subsection{Stress-dependent glycolytic drive}\label{isfgd1}

Setting
\begin{gather}\label{ujnng}
    h=\frac{1}{1+s_0+\kappa\ovl{s}}
\end{gather}
the self-consistency condition reads
\begin{gather}
    \ovl{s}=P(h)-u(J\,\ovl{s})C(h)~~,
\end{gather}
where both per-cell production and per-cell consumption now depend on $\ovl{s}$ through $h$ (and are given respectively by (\ref{yhnal}) and (\ref{yhnal2}) with $h$ in place of $h_0$). Because the right-hand side of the above equation decreases with $\ovl{s}$, the steady state is still unique. 
The linear relaxation rate however changes to
\begin{gather}
    \Gamma=1+\frac{J\,C}{(1+J\,\ovl{s})^2}+\kappa h^2(\mu_p+u\,\mu_c)
\end{gather}
with $\mu_p$ and $\mu_c$ the fractions of producers and consumers, respectively:
\begin{gather}
\mu_p=\avg{\theta(h-r)}~~,\\
\mu_c=\avg{\theta(r-h)}~~.
\end{gather}
So, in the linear approximation, the steady state becomes more stable upon replacing $h_0$ with $h$. 

In the limit $J\to\infty$ the clean state has $\ovl{s}=0$; since $h=h_0$ for $\ovl{s}=0$, the clean state is unaffected by (\ref{ujnng}), in that it exists for $\avg{r}>h_0$. Likewise, the transition point remains that of the base model. On the acidic branch, though, one must have
\begin{gather}\label{wnhsa}
    \ovl{s}=h-\avg{r}~~.
\end{gather}
Close to the transition point, 
\begin{gather}\label{qnxxx}
    h\simeq h_0-\kappa h_0^2\ovl{s}~~,
\end{gather}
which gives
\begin{gather}\label{ebima}
    \ovl{s}\simeq \frac{h_0-\avg{r}}{1+\kappa h_0^2}~~.
\end{gather}
Note that
\begin{gather}
-\frac{d\ovl{s}}{d\avg{r}}=\frac{1}{1+\kappa h^2}~~,
\end{gather}
which increases as $h$ decreases. In other terms, the slope of the overflow curve $\ovl{s}$ versus $h_0-\avg{r}$ increases with $\ovl{s}$, so that it is convex when plotted versus $\avg{r}$. When $h_0$ is changed at fixed $\avg{r}$, instead, one has
\begin{gather}
\frac{d\ovl{s}}{dh_0}=\frac{1}{(1+\kappa h^2)(1+\kappa h_0 \ovl{s})^2}~~,
\end{gather}
which decreases as $\ovl{s}$ increases, leading to a concave overflow curve. On the other hand, when plotted against the actual glycolytic drive $h$, $\ovl{s}$ is linear as in the base model.

In general, (\ref{wnhsa}) corresponds to a quadratic equation in $\ovl{s}$ whose positive solution is given by
\begin{gather}\label{qwopi}
    \ovl{s}=\frac{1}{2\kappa}\left[-\kappa\avg{r}-S_0+\sqrt{(S_0+\kappa\avg{r})^2+4\kappa(1-\avg{r} S_0)}\right]~~,
\end{gather}
with $S_0=1+s_0$. (\ref{qwopi}) describes the bulk acid stress away from the transition point. 

For $J\to 0$, i.e. when cross-feeding is prohibited, one has $\ovl{s}=P(h)$. For $\kappa h_0\ovl{s}\ll 1$ (weak inhibition), (\ref{qnxxx}) holds and (using $dP/dh=\mu_p$)
\begin{gather} 
\ovl{s}\simeq \frac{P(h_0)}{1+\kappa h_0^2\mu_p}~~.
\end{gather}
Glycolysis inhibition thus reduces bulk stress by a factor $1+\kappa h_0^2\mu_p$. Comparing with (\ref{ebima}), one sees that, since $0<\mu_p<1$, acid stress is higher when $J\to 0$: the stress reduction due to inhibition of glycolysis is therefore larger when cross-feeding is active. This is due to the fact that, when cross-feeding is inhibited, a lower glycolytic drive only reduces production; by contrast, in presence of cross-feeding, a lower drive both reduces production and increases consumption, leading to a lower acid stress.

To establish that the limit $s_{\max}=K_a(1/\avg{r}-1-s_0)$ is approached for $\kappa\to\infty$, we first note that $\kappa\ovl{s}\equiv z$ is bound to be finite when $\kappa\to\infty$, since $0\leq \kappa\ovl{s}\leq 1/\avg{r}-1-s_0$. Next, note that the condition $\ovl{s}=h-\avg{r}$ is equivalent to
\begin{gather}
z^2+(1+s_0+\kappa\avg{r})z=\kappa[1-\avg{r}(1+s_0)]~~.
\end{gather}
Dividing both sides by $\kappa$ and taking the limit $\kappa\to\infty$ one is left with
\begin{gather}
\avg{r}z=1-\avg{r}(1+s_0)~~,
\end{gather}
i.e. $z=1/\avg{r}-1-s_0$. In physical units, this limit corresponds precisely to $s_{\max}$.

\subsection{Acid-flux dependent stress levels}\label{isfgd2}

We assume that each cell experiences a local level of acid stress that differs from the bulk (self-consistent) value by a small amount, proportional to its own feedback. In particular, for cell $i$, 
\begin{gather}
\ovl{s}_i=\ovl{s}+\ovl{\epsilon}\,f_i~~,
\end{gather}
with $\ovl{\epsilon}>0$. In physical terms, if the correction is modulated solely by diffusion, the quantity $\ovl{\epsilon} f_i$ should be proportional to $v_i/(D\ell)$, with $v_i$ the cell's acid flux, $D$ the acid's diffusion constant and $\ell$ the linear size of the cell. This change only affects producers if the glycolytic drive depends on $\ovl{s}$; the production side of the base model is therefore unaffected. For simplicity, we therefore set the glycolytic drive to $h_0$. On the other hand, the uptake system should now respond to the local value of the acid stress. Hence, for consumers one has
\begin{gather}
\ovl{s}_i=\ovl{s}-\ovl{\epsilon}\,u(J\,\ovl{s}_i)\,(r_i-h_0)~~.
\end{gather}
This is an equation in $\ovl{s}_i$ that has a unique solution $0<\ovl{s}_i\leq s$. For $J\,\ovl{s}_i\ll 1$, $u\simeq J\,\ovl{s}_i$ so that $\ovl{s}_i=\ovl{s}/(1+\ovl{\epsilon}\,J\,(r_i-h_0))$. It follows that, in this limit, the consumption capacity of the base model is replaced by

\begin{gather}
C_{\text{eff}}\simeq \avg{\frac{(r-h_0)\theta(r-h_0)}{1+\ovl{\epsilon}\,J\,(r-h_0)\theta(r-h_0)}}<C~~.
\end{gather}
So in this limit the net effect of local depletion is that consumption grows sublinearly with $r-h_0$, leading to an increase of $\ovl{s}$ in the clean phase. Note that $\ovl{\epsilon}$ has the same units of $\ovl{s}$, so it is related to its counterpart in physical units ($\epsilon$) by $\ovl{\epsilon}=\epsilon/(\gamma\rho)$. This means that $\ovl{\epsilon}\,J=\epsilon/K_s$.

The bulk stress level is ultimately obtained from
\begin{gather}
    \ovl{s}=P-\avg{u(J\ovl{s}_r)(r-h_0)\theta(r-h_0)}~~,
\end{gather}
where $\ovl{s}_r$ denotes the local stress experienced by a consumer with respiratory investment $r$, which is given by the positive solution of the quadratic equation
\begin{gather}
\ovl{s}_r=\ovl{s}-\ovl{\epsilon}\,u(J\ovl{s}_r)(r-h_0)~~.
\end{gather}

For $J\to\infty$, a consumer with respiratory investment $r$ saturates ($u\to 1$) if $\ovl{s}_r>0$, i.e. if $\ovl{s}>\ovl{\epsilon}(r-h_0)$; otherwise it depletes its microenvironment ($\ovl{s}_r\to 0$) and $\ovl{s}\simeq\ovl{\epsilon}\,u\,(r-h_0)$, implying a per-cell consumption given by $\ovl{s}/\ovl{\epsilon}$. It follows that 
\begin{gather}
    U=\avg{\min\{(r-h_0)\theta(r-h_0),\ovl{s}/\ovl{\epsilon}\}}~~,
\end{gather}
where the first argument comes from saturated consumers and the second from consumers that have depleted their surroundings of acid. Note that the latter value is the same for all consumers. The self-consistency condition $\ovl{s}=S-uC\equiv S-U$ has a unique solution. In the clean phase, $S<C$ and $\ovl{s}$ is of order $\ovl{\epsilon}$, while the acidic phase is unchanged (i.e. $\ovl{s}\simeq S-C\gg\ovl{\epsilon}$). The base model is recovered for $\ovl{\epsilon}\to 0$.

\subsection{Acid-driven inhibition of respiration leads to bistability and hysteresis}\label{ymdwl}

Consider a closed system with feedback function 
\begin{gather}\label{dfghx2}
f=
\begin{cases}
h_0-g(s)\,r&\text{for $\,g(s)\,r<h_0$}\\
-u(s)(g(s)\,r-h_0)&\text{for $g(s)\,r>h_0$}
    \end{cases}~~.
\end{gather}
First note that, under (\ref{dfghx2}), a cell with respiratory investment $r$ consumes acid if $r>\ovl{h}\equiv h_0/g$; since $r\leq 1$, consumers exist only if $\ovl{h}<1$, i.e. if $g>h_0$ or 
\begin{gather}\label{yhanf}
    \ovl{s}<\kappa_g(1/h_0-1)~~.
\end{gather}
Next, note that $f$ can be written as
\begin{gather}
f=g(s)f_0(\ovl{h})~~,
\end{gather}
where $f_0$ is the feedback function of the base model with $\ovl{h}$ in place of $h_0$. This implies that the self-consistency condition for this model can be written in terms of that of the base model, provided one replaces $h_0$ with $\ovl{h}$. For instance, one has
\begin{gather}\label{tgslk}
    m(\ovl{s})=g(\ovl{s})
    \left[P(\ovl{h})-u(J\,\ovl{s})C(\ovl{h})\right]~~,
\end{gather}
with $P(\ovl{h})$ and $C(\ovl{h})$ the per-cell production and the per-cell consumption capacity of the base model at glycolytic drive $\ovl{h}$. The function $m(\ovl{s})-\ovl{s}$, whose zeros correspond to bulk stress levels, is plotted in Supporting Information, Fig. \ref{vvvnm}. One sees that up to three solutions can occur. Indeed, for $\beta=0$ (or $p(r)=1$), one has $P(\ovl{h})=\ovl{h}^2/2$ and $C(\ovl{h})=(1-\ovl{h})^2/2$ for $\ovl{h}\leq 1$, so that the condition $\ovl{s}=m(\ovl{s})$  becomes 
\begin{multline}
    2\kappa_g\ovl{s}(\kappa_g+\ovl{s})(1+J\ovl{s})\\
=h_0^2(\kappa_g+\ovl{s})^2(1+J\ovl{s})-J\ovl{s}\left[\kappa_g(1-h_0)-h_0\ovl{s}\right]^2
\end{multline}
if (\ref{yhanf}) holds. This is a cubic equation in $\ovl{s}$. Because $m(\ovl{s})-\ovl{s}$ is proportional to $\dot{\ovl{s}}$, stable solutions have $m'<1$ (see (\ref{gsjbh})), i.e. they must cross zero from above. 

(For $\ovl{s}>\kappa_g(1/h_0-1)$, i.e. if (\ref{yhanf}) does not hold, $\ovl{h}>1$ and all cells are acid producers; hence $C(\ovl{h})=0$, $P(\ovl{h})=\int_0^1(\ovl{h}-r)dr=\ovl{h}-1/2$, and $\ovl{s}$ satisfies
\begin{gather}
2(\kappa_g+\ovl{s})(h_0-\ovl{s})=\kappa_g~~,
\end{gather}
which is quadratic. One can check numerically that this equation has at most one solution with $\ovl{s}>\kappa_g(1/h_0-1)$, and it is stable.)

To establish when bistability occurs under (\ref{yhanf}), we focus on the limit $J\to\infty$. On the clean solution, one must have $\ovl{s}\sim 1/J$, $g\simeq 1$, $\ovl{h}\simeq h_0$ and $u<1$; in this case, (\ref{tgslk}) reduces to the corresponding equation for the base model. The clean regime therefore exists for $\avg{r}>h_0$. On the acidic solution, one must have $\ovl{s}\sim O(1)$ and $u\simeq 1$; because $P(\ovl{h})-C(\ovl{h})=\ovl{h}-\avg{r}$, in this case one has $m(\ovl{s})\simeq h_0- g(\ovl{s})\avg{r}$. Acidic solutions therefore solve $\ovl{s}\simeq h_0- g(\ovl{s})\avg{r}$, i.e.
\begin{gather}\label{rfvbn}
    \eta(\ovl{s})\equiv h_0-\frac{\avg{r}}{1+\ovl{s}/\kappa_g}-\ovl{s}=0~~.
\end{gather}
Because $\eta\to -\infty$ for $\ovl{s}\to\infty$, (\ref{rfvbn}) can have a stable solution (i.e. $\eta$ can cross zero from above) only if $\eta$ has a maximum where $\eta>0$. But
\begin{gather}
\eta'=\frac{\avg{r}/\kappa_g}{(1+\ovl{s}/\kappa_g)^2}-1\leq\frac{\avg{r}}{\kappa_g}-1~~.
\end{gather}
For $\kappa_g\geq\avg{r}$ (weak repression), $\eta'<0$ so $\eta$ decreases for all $\ovl{s}$, implying that (\ref{rfvbn}) only has one positive solution if $\eta(0)=h_0-\avg{r}>0$ i.e. $\avg{r}<h_0$. Hence the scenario of the base model in which the system is clean for $\avg{r}>h_0$ and acidic for $\avg{r}<h_0$ is recovered if respiration repression is weak ($\kappa_g\geq\avg{r}$). If $\kappa_g<\avg{r}$ (strong repression), though, $\eta$ has a maximum at $\ovl{s}^*=\sqrt{\kappa_g\avg{r}}-\kappa_g$, where $\eta(\ovl{s}^*)=h_0-2\sqrt{\kappa_g\avg{r}}+\kappa_g$. So a stable acidic solution exists if $h_0>2\sqrt{\kappa_g\avg{r}}-\kappa_g$. Hence, for strong respiration repression, clean and acidic solutions coexist for
\begin{gather}
    2\sqrt{\kappa_g\avg{r}}-\kappa_g<h_0<\avg{r}~~,
\end{gather}
since $\avg{r}-2\sqrt{\kappa_g\avg{r}}+\kappa_g=(\sqrt{\avg{r}}-\sqrt{\kappa_g})^2>0$. These two bounds correspond to the phase boundaries shown in Fig. 6A of the main text. For finite $J$, the picture is qualitatively similar, but solutions must be computed numerically. In particular, the window of bistability is found to close as $J$ decreases.

Finally, we stress that, in order to obtain hysteresis in experiments, one would have to change $s_0$ much more slowly compared to the relaxation rate of $\ovl{s}$. Clearly, in order for the system to remain on a stable branch until that solution disappears, the population must remain the same as $s_0$ is varied.

\pagebreak

\begin{table*}[t]
  \centering
  \renewcommand{\arraystretch}{1.4}
  \begin{tabular}{|l|c|}
    \hline
    Quantity & Associated variable (in physical units) \\ \hline
    Remediation strength    & $J=\dfrac{\gamma\rho}{K_s}$ \\ \hline
    Production              & $P=\gamma\rho\,\big\langle (h_0-r)\,\theta(h_0-r)\big\rangle$ \\ \hline
    Consumption capacity    & $C=\gamma\rho\,\big\langle (r-h_0)\,\theta(r-h_0)\big\rangle$ \\ \hline
    Total supply            & $S=s_a+P$ \\ \hline
    Gain from cross-feeding & $G=1+\dfrac{C}{K_s+s}$ \\ \hline
    Acid consumption        & $U=C\,\dfrac{s}{K_s+s}$ \\ \hline
  \end{tabular}
    \caption{Definitions of the main quantities entering the model (in physical units).   \label{tab:summary}}
\end{table*}

\begin{table*}[t]
  \centering  
  \renewcommand{\arraystretch}{1.5}
  \begin{tabular}{|l|l|c|c|}
    \hline
    Quantity & Limit
      & \shortstack{Closed system\\($s_a=0$)}
      & \shortstack{Open system\\($s_a>0$)} \\ \hline
    Steady state
      & any $J$
      & $s=P-\dfrac{sC}{K_s+s}$
      & $s=s_a+P-\dfrac{sC}{K_s+s}$ \\ \hline
    \multirow{2}{*}{Bulk stress}
      & $J\to\infty$
      & $s=\max\{0,\,\gamma\rho\,(h_0-\langle r\rangle)\}$
      & $s=\max\{0,\,s_a+\gamma\rho\,(h_0-\langle r\rangle)\}$ \\ \cline{2-4}
      & $J\to0$
      & $s=P$
      & $s=s_a+P$ \\ \hline
    \multirow{2}{*}{Acid consumption}
      & $J\to\infty$
      & $U=\min\{P,C\}$
      & $U=\min\{S,C\}$ \\ \cline{2-4}
      & $J\to0$
      & $U\to0$
      & $U\to0$ \\ \hline
    \multirow{2}{*}{Crossover width}
      & $J\gg1$
      & $\sqrt{K_sP}$
      & $\sqrt{K_sS}$ \\ \cline{2-4}
      & $J\to0$
      & none
      & none \\ \hline
  \end{tabular}
  \caption{Behavior of the bulk stress $s$, acid consumption $U$ and crossover width in the two limits of the remediation strength ($J\to0$ and $J\to\infty$), for closed and open systems. Quantities are in physical units; $P$, $C$, $S$ and $U$ are defined in Table~\ref{tab:summary}. \label{tab:limits}}
\end{table*}

\begin{figure*}
    \centering
\includegraphics[width=1\linewidth]{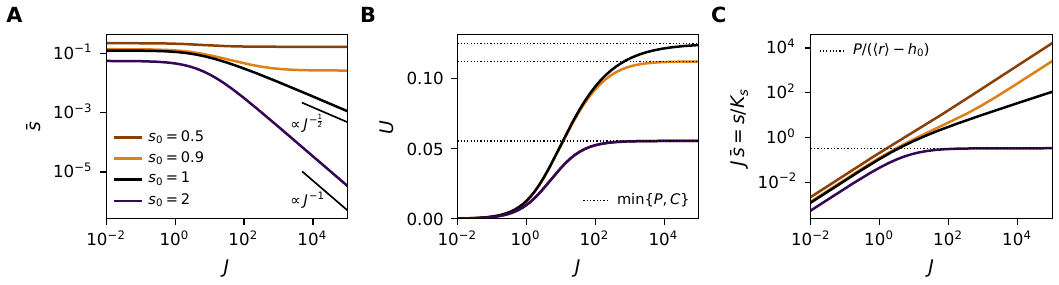}
    \caption{Closed system ($\ovl{s}_a=0$) with $\beta=0$ ($\avg{r}=1/2$) and different values of $s_0$ (the system is acidic for $s_0<1$ and clean for $s_0>1$). (A) Bulk acid stress $\ovl{s}$ versus remediation strength $J$. For $J\lesssim 1$ cross-feeding is ineffective and $\ovl{s}\simeq P$. For large $J$, $\ovl{s}\simeq P/\left[J(\avg{r}-h_0)\right]\sim J^{-1}$ in the clean phase and $\ovl{s}\sim 1/\sqrt{J}$ at the transition, while $\ovl{s}\simeq h_0-\avg{r}$ (constant) in the acidic phase. (B) Per-cell consumption $U=uC$ versus remediation strength $J$. For $J\to\infty$, $U$ saturates to $\min\{P,C\}$ (dotted lines). (C) Acid stress in units of $K_s$ (i.e. $J\bar s$) versus remediation strength $J$. Stress saturates in the clean phase, while it grows as $\sqrt{J}$ at the transition and as $J$ in the acidic phase.}
 \label{jsnsm}
\end{figure*}

\begin{figure*}
    \centering
\includegraphics[width=1\linewidth]{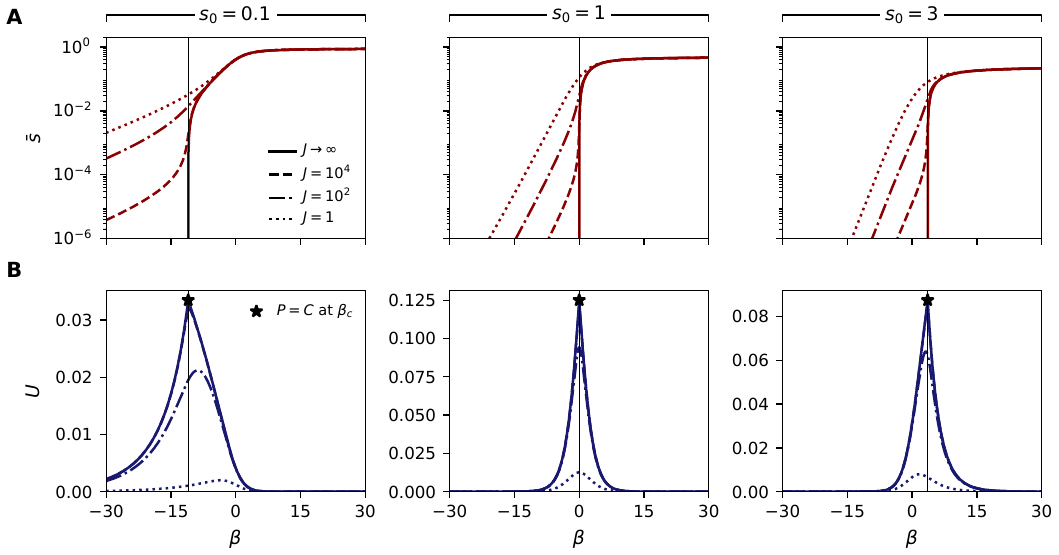}
    \caption{Closed system ($\ovl{s}_a=0$), exponentially-biased population. (A) Bulk acid stress $\ovl{s}$ versus $\beta$ for three values of $s_0$ and different remediation strengths. (B) Per-cell consumption $U=uC$ versus $\beta$ for three values of $s_0$ and different remediation strengths. For $J\to\infty$, $U$ peaks at $\beta=\beta_c$, where $P=C=\avg{|r-\avg{r}|}/2$ (star). At finite $J$, the peak is lower and shifted.}
 \label{jsnsm1}
\end{figure*}

\begin{figure*}
    \centering
\includegraphics[width=1\linewidth]{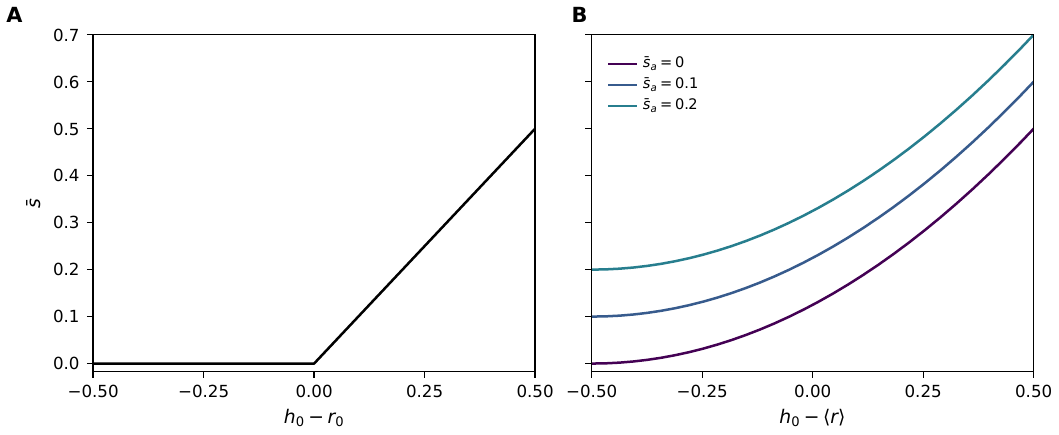}
    \caption{(A) Threshold-linear overflow behavior in a homogeneous population with $p(r)=\delta(r-r_0)$. (B) Overflow line for a heterogeneous exponentially-biased population without cross-feeding ($J\to 0$) and different values of $\ovl{s}_a$. Bulk stress is given by $\ovl{s}=\ovl{s}_a+P$.}
 \label{tskdm}
\end{figure*}

\begin{figure*}
    \centering
\includegraphics[width=1\linewidth]{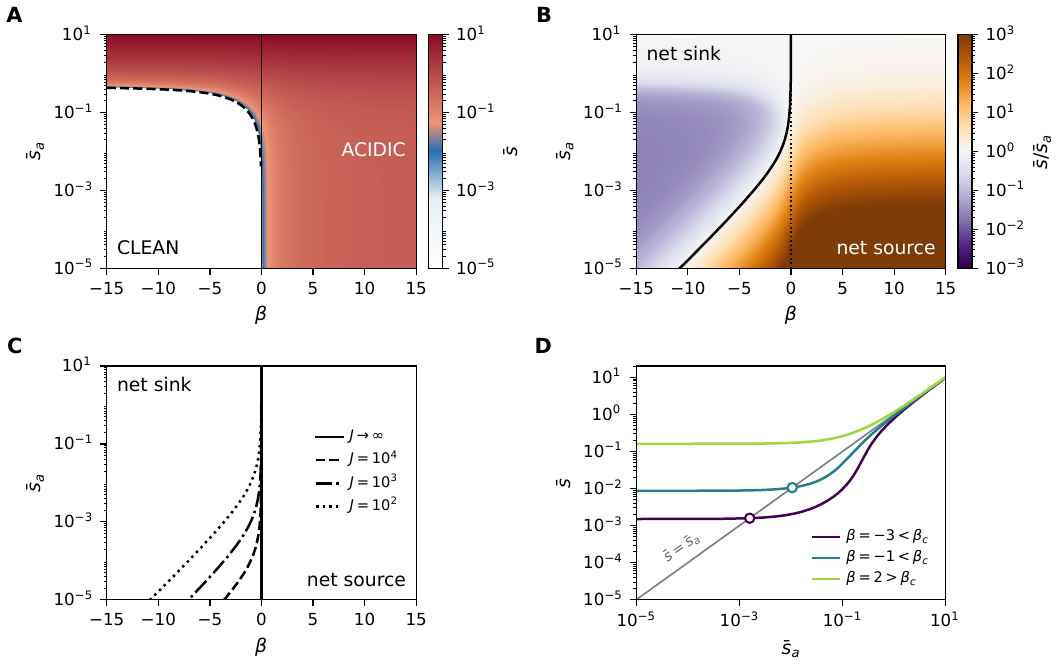}
    \caption{Net sink/source boundary for an open system ($\ovl{s}_a>0$), exponentially-biased population, $s_0=1$. The population is a net acid sink if $\ovl{s}<\ovl{s}_a$ ($m<0$) and a net source if $\ovl{s}>\ovl{s}_a$ ($m>0$). (A) Bulk acid stress $\ovl{s}$ for $J\to\infty$ in the $(\beta,\ovl{s}_a)$ plane. Continuous line: sink/source boundary $\beta=\beta_c$. Dashed line: boundary between the clean and the partially remediating phase. (B) Ratio $\ovl{s}/\ovl{s}_a$ for $J=10^2$. The black line represents the sink/source boundary $\ovl{s}=\ovl{s}_a$ at this value of $J$. (C) Sink/source boundary for different values of $J$. The line $\beta=\beta_c$ is approached for $J\to\infty$. (D) Bulk acid stress $\ovl{s}$ versus $\ovl{s}_a$ for $J=10^2$ and different values of $\beta$, corresponding to vertical cuts in panel (B). The population is a net source (resp. sink) above (resp. below) the diagonal $\ovl{s}=\ovl{s}_a$. The curves cross the diagonal for $\beta<\beta_c$.}
 \label{sufjj}
\end{figure*}

\begin{figure*}
    \centering
    \includegraphics[width=1\linewidth]{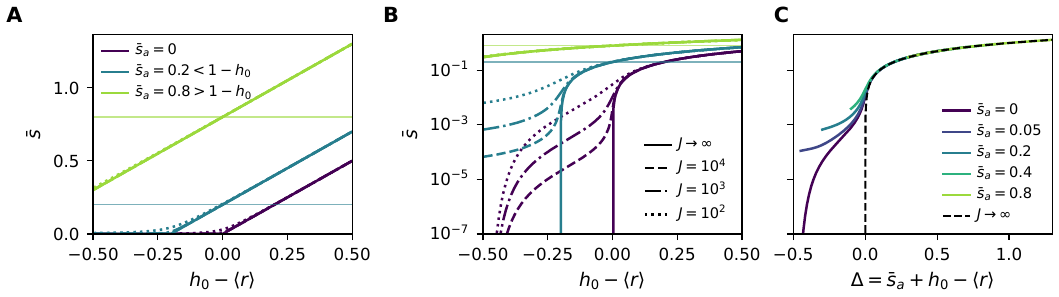}
    \caption{Open system ($\ovl{s}_a>0$), exponentially biased population, $s_0=1$. (A,B) Bulk acid stress $\ovl{s}$ versus $h_0-\langle r\rangle$, obtained by varying $\beta$, for three values of external load and different remediation strengths in linear (A) and logarithmic (B) scales. (C) Bulk acid stress $\ovl{s}$ versus supply-capacity imbalance $\Delta$ for $J=10^3$ and different external loads $\ovl{s}_a$. The dashed line corresponds to $J\to\infty$ ($\ovl{s}=\max\{0,\Delta\}$).}
    \label{figS4S5}
\end{figure*}

\begin{figure*}
    \centering
    \includegraphics[width=1\linewidth]{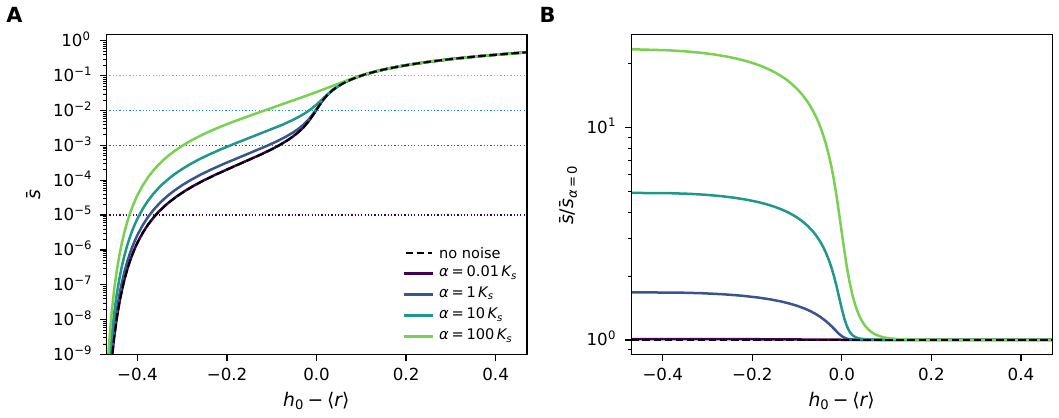}
    \caption{Sensing noise in a closed system ($\ovl{s}_a=0$) for $s_0=1$ and $J=10^3$. Each cell experiences an acid stress drawn from a Gamma distribution with mean $s$ and variance $\alpha s$; $\alpha$ is given in units of $K_s$. (A) Bulk acid stress $\ovl{s}$ versus $h_0-\avg{r}$ for increasing noise strength. The black dashed line corresponds to the noiseless case. Dotted lines mark the smallest acid level a single cell can resolve for each $\alpha$, i.e. $s=\alpha$ or $\ovl{s}=\alpha/(J K_s)$. Noise increases bulk stress only in the clean phase, where $u$ is not saturated, and the population keeps the bulk stress below $\alpha$. (B) Ratio between stress with and without sensing noise. The ratio tends to $K_{s\text{,eff}}/K_s$ deep in the clean phase, and to 1 deep in the acidic phase.}
    \label{ajfbb}
\end{figure*}

\begin{figure*}
    \centering
    \includegraphics[width=0.48\linewidth]{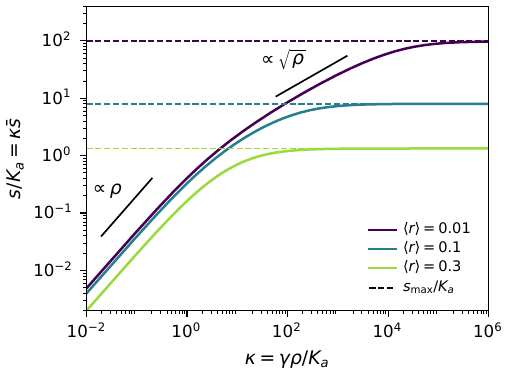}
    \caption{Closed system ($\ovl{s}_a=0$), exponentially-biased population, $s_0=1$, $J\to\infty$. Density dependence of the acid stress in units of $K_a$ on the acidic branch in the presence of acid-dependent glycolytic drive. Stress grows linearly with $\rho$ for small $\kappa$, as $\sqrt{\rho}$ for intermediate $\kappa$, and saturates at $s_{\max}/K_a=1/\avg{r}-1-s_0$ (dashed lines) for large $\kappa$.}
    \label{SI_smax}
\end{figure*}

\begin{figure*}
    \centering
    \includegraphics[width=1\linewidth]{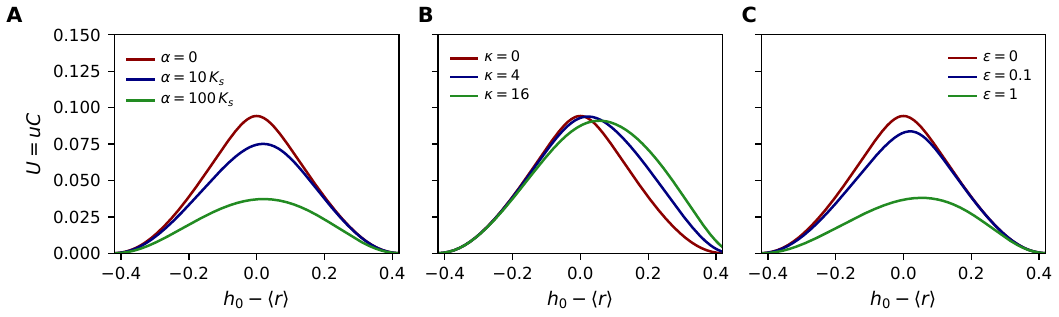}
    \caption{Closed system ($\ovl{s}_a=0$), exponentially-biased population, $s_0=1$, $J=10^2$. Per-cell consumption $U=uC$ versus $h_0-\avg{r}$ for the three extensions displayed in Fig. 4. (A) Sensing noise with different strengths $\alpha$. (B) Acid-dependent glycolytic drive with different inhibition strengths $\kappa$. (C) Acid-flux-dependent local stress with different local impact factors $\epsilon$. Note that in each case consumption is lowered and shifted to the acidic phase compared to the base model.}
    \label{tgskj}
\end{figure*}

\begin{figure*}
    \centering
    \includegraphics[width=0.48\linewidth]{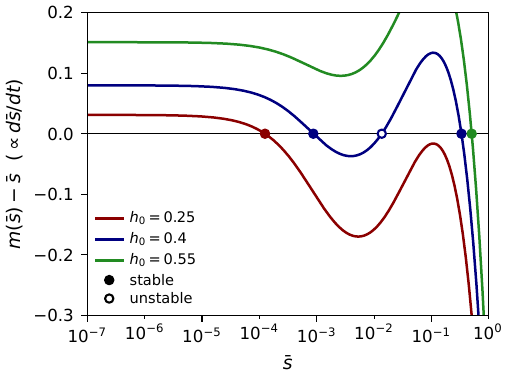}
    \caption{Rate function $m(\ovl{s})-\ovl{s}$ versus $\ovl{s}$ for a closed system ($\ovl{s}_a=0$) with acid-driven repression of respiration, for $\beta=0$, $\kappa_g=0.05$,  $J=10^3$ (same parameters of Fig. \ref{fig6}B) and different values of the glycolytic drive $h_0$.  Since $\dot{\ovl{s}}=m(\ovl{s})-\ovl{s}$, stationary bulk stress levels are the zeros of the rate function and are stable (resp. unstable) when the rate function crosses zero from above (resp. below). One stable solution exists for sufficiently small and sufficiently large $h_0$, while two stable solutions coexist for intermediate values of $h_0$.}
    \label{vvvnm}
\end{figure*}

\end{document}